\documentclass[journal,onecolumn,10pt,final]{IEEEtran}
\usepackage[T1]{fontenc}
\usepackage{microtype}
\usepackage{amsmath,amssymb,amsthm,booktabs,array,float}
\usepackage{xcolor,tikz}
\usetikzlibrary{arrows.meta}
\usepackage[hidelinks,bookmarksnumbered]{hyperref}
\hypersetup{pdftitle={From Distance Verification to Quantum LDPC Code Design},pdfauthor={Tenka Ogawa and Kenta Kasai},pdflang={en}}
\newcommand{\tricode}[3]{[\![#1,#2,#3]\!]}
\definecolor{firstHalf}{HTML}{105D96}
\definecolor{secondHalf}{HTML}{AF460F}
\theoremstyle{definition}
\newtheorem{theorem}{Theorem}
\newtheorem{corollary}{Corollary}
\makeatletter
\newcommand{\paperlabel}[2]{\phantomsection\def\@currentlabel{#2}\label{#1}}
\makeatother

\newtheorem{definition}{Definition}
\newtheorem{example}{Example}
\newenvironment{alglist}{\begin{enumerate}\setlength{\itemsep}{2pt}\setlength{\parskip}{0pt}\setlength{\parsep}{0pt}}{\end{enumerate}}

\begin{document}
\title{From Distance Verification\\to Quantum LDPC Code Design}
\author{\makebox[.35\linewidth][c]{Tenka Ogawa}\makebox[.35\linewidth][c]{Kenta Kasai}\\[1pt]
{\small \makebox[.35\linewidth][c]{\href{mailto:odashima.t.085c@m.isct.ac.jp}{\texttt{odashima.t.085c@m.isct.ac.jp}}}\makebox[.35\linewidth][c]{\href{mailto:kenta@ict.eng.isct.ac.jp}{\texttt{kenta@ict.eng.isct.ac.jp}}}}\\[4pt]
{\small Department of Information and Communications Engineering, School of Engineering}\\
{\small Institute of Science Tokyo, Tokyo 152-8550, Japan}}
\maketitle
\thispagestyle{empty}
\pdfbookmark[0]{From Distance Verification to Quantum LDPC Code Design}{title}
\begin{abstract}
Certifying a target distance for a high-rate quantum low-density parity-check (LDPC) code requires ruling out every nontrivial logical operator of lower weight. A search can start from a single qubit or from the qubits on a short cycle. When a code symmetry relates several such seeds, one representative suffices. We use this observation to choose a cyclic symmetry before specifying the check matrix entries. For pair-partition (PP) codes, we supplement translations within block columns with a shift that cycles the two halves of the array in parallel. For lifted product (LP) codes, we introduce a cyclic direct factor whose order can vary independently of the check weights. For seeds of size $j$, a shift of period $m$ groups at least $m/\gcd(m,j)$ translation classes in the PP construction and at least $m/\gcd(m,j)$ individual seeds in the LP construction. We construct five codes with rates of at least $1/5$ and certified minimum distances of at least 36. For a PP code with affine permutation matrices and check weight 8, we design a recurrence that leaves only ten single-qubit seeds per sector. By selecting the initial columns and recurrence coefficients, we obtain a $\tricode{3880}{974}{40}$ code.
\end{abstract}

\section{Introduction}\label{sec:en:1}
Quantum low-density parity-check (LDPC) codes should combine a high encoding rate with a large minimum distance while keeping the number of qubits per check small. A single nontrivial logical operator gives an upper bound on the minimum distance. Certifying a target distance, however, requires ruling out every nontrivial logical operator of lower weight. When we must repeat this search for many candidates, which symmetries should we build into the codes to avoid redundant searches?

The support of a logical operator is the set of qubits on which it acts. One approach starts with a subset of this support, called a seed, and extends it by adding qubits~\cite[Sec.~V]{cluster}. We can take as a seed the qubits on a short cycle~\cite[Supplement, Sec.~E.2, Lemma P15]{hz} in the Tanner graph~\cite{tanner}, which records the incidences between qubits and checks. A permutation of the qubits that preserves the sets of X and Z checks separately maps a nontrivial logical operator to another of the same weight. Thus, if such permutations relate several seeds, it suffices to search from one representative~\cite[Supplement, Lemma P5]{hz}~\cite[Sec.~2.2]{qed}.

In pair-partition (PP) codes built from circulant permutation matrices (CPMs), adding a common offset to the qubit indices within all block columns preserves the sets of X and Z checks. This translation symmetry holds for every choice of the CPM shifts and has been used for distance verification~\cite[Proposition~4 and Algorithm~2]{pp}~\cite[Appendix~B.1]{lee}. A translation leaves each qubit in its original block column. It therefore cannot relate two seeds that occupy different sets of block columns.

We arrange the block columns in two halves of $m$ columns each. We advance both halves cyclically by one column and simultaneously multiply the index within each column by a field element of order $m$. We choose the initial CPM shifts in the two halves subject to the pairing conditions of the two-branch construction over a finite field~\cite[Definition~1 and Theorem~2]{two}. The cyclic shift then determines the remaining columns. This additional symmetry relates classes of seeds that remain distinct under translation. We retain the column pairs and both symmetries when extending the construction to affine permutation matrices (APMs). In this PP construction the period $m$ fixes the check weight at $2m$.

Can we choose the period while keeping the checks light? For lifted product (LP) codes~\cite[Sec.~III-D]{lp}, we let the cyclic shift act within each block column. As in Mitten codes~\cite[Definition~4]{mitten} and ZSZ--LP codes~\cite[Sec.~2.4]{hong}, the entries of the two factor matrices are sums of permutation matrices for left and right multiplication in a finite group. Multiplication by an element of the center, which commutes with every group element, commutes with both actions. The resulting symmetry of the checks~\cite[Appendix~D.3, Eq.~(133)]{hong} can be used for distance verification~\cite[Appendix~B.2]{qed}. If the center contains only the identity, however, this operation fixes every qubit.

We take the direct product of a finite group $K$ with a cyclic group of order $m$ and construct the factors over $G=K\times(\mathbb Z/m\mathbb Z)$. Since $Z(G)=Z(K)\times(\mathbb Z/m\mathbb Z)$, advancing the cyclic coordinate by $(x,c)\mapsto(x,c+1)$ in every block column preserves the checks even when $K$ has trivial center. This holds for every choice of group elements in the factor matrices. The counts of distinct permutation matrices in the entries determine the check weights. Keeping these counts fixed lets us vary the period without changing the check weights. For fixed $K$ and fixed block dimensions of the factors, the code length grows linearly with $m$.

The choice of period depends on the number $j$ of qubits in a seed. For single-qubit seeds~\cite[Supplement, Sec.~5.3]{cheng}~\cite[Sec.~2.2]{qed}, it suffices to count the positions a qubit can reach. A larger seed can return to itself as a set before a full period elapses if its qubits exchange positions. We count the translation classes related by the shift in the PP construction and the individual seeds related by the shift in the LP construction. Each count is at least $m/\gcd(m,j)$ and equals $m$ when $m$ and $j$ are coprime (Theorems~\ref{thm:orbits} and~\ref{thm:lp-orbits}).

The matrix entries determine where short cycles occur, but we can restrict the required cycle lengths in advance. For a target distance $D$ we must search through weight $D-1$. Given lower bounds on column weight and girth, the bipartite Moore bound~\cite[Corollary~1]{hoory} restricts the values of $j$ needed for searches from cycles of length $2j$~\cite[Supplement, Sec.~E.2, Lemma P15]{hz}. Subject to constraints on length and check weight, we choose a period that makes the lower bound $m/\gcd(m,j)$ large for the required seed sizes and construct codes admitting the corresponding shift as an automorphism.

Codes with the same symmetry can have different minimum distances, so we verify the distance for each selected code. For the two CPM--PP codes and the length-2,920 APM--PP code, we started from short cycles. For the length-3,880 APM--PP code we started from single qubits. The cyclic shift groups the 40 translation classes into ten orbits. We chose the initial columns and the recurrence to preserve this symmetry and discarded candidates for which we found a light nontrivial logical operator with a shift-invariant support. In certifying the distance of the selected code, we imposed no symmetry on the support. For the LP example, we chose the period with short cycles in mind. To certify the distance, we adapted the search partition of~\cite[Sec.~3.6]{qed} to our construction. For supports meeting the last block column, we start from single qubits in that column and search from one representative per set of cyclically equivalent seeds. For supports disjoint from that column, we examine the kernels of both factors.

We constructed five quantum LDPC codes with rates of at least $1/5$ and certified minimum distances of at least 36 (Table~\ref{tab:codes}). For the $\tricode{2920}{734}{d}$ APM--PP code with check weight 8, we proved $36\le d\le40$. For a length-3,880 code with the same column and row weights, we excluded nontrivial logical operators through weight 38 in both sectors. Even parity and a nontrivial X logical operator of weight 40 then give $\tricode{3880}{974}{40}$. The $\tricode{2310}{462}{36}$ LP code has checks of weights 9 and 10.

Section~\ref{sec:en:2} derives the required seed sizes from the target distance. Sections~\ref{sec:en:3} and~\ref{sec:en:4} describe the symmetries used to group seeds and the corresponding constructions for CPM--PP and LP codes, respectively. We extend the PP construction to APMs in Appendix~\ref{app:apm}. Section~\ref{sec:en:5} describes the verification procedure, and Section~\ref{sec:en:6} shows how to generate the APM arrays from their initial columns and gives the distance guarantees for all five codes. Appendix~\ref{app:screen} describes how we selected the coefficients.

\section{Certifying a lower bound on the minimum distance}\label{sec:en:2}
We consider binary Calderbank--Shor--Steane (CSS) codes~\cite{css,steane} without assuming a particular construction. The weights of the logical operators we must exclude to certify the target distance restrict the number of qubits needed in a seed. We can obtain this range before specifying the matrix entries.

Suppose we have found a nontrivial logical operator of weight $D$. How can we certify that its weight is minimal? We ask whether any nontrivial logical operator has weight at most $W=D-1$. Finding one of weight $w\le W$ lowers the upper bound to $w$, and we continue the search. Ruling out all such operators gives $d\ge D$, which together with the known upper bound $d\le D$ establishes $d=D$~\cite[Proposition~6.1]{witness}.

We divide this decision problem into searches that each require the support to contain a specified set of qubits, called a seed. Section~\ref{sub:coverage} shows which searches column symmetry allows us to omit. Section~\ref{sub:cycles} uses lower bounds on column weight and girth to choose seeds from short cycles so that every support of interest contains at least one seed.

For a set $A$, write
\[
 \mathfrak S(A):=\{\pi:A\to A\mid \pi\text{ is bijective}\}
\]
for the symmetric group on $A$. For each code, let $\mathcal Q$ denote its qubit index set. Permutations of the columns of its check matrices belong to $\mathfrak S(\mathcal Q)$.

\subsection{Searches from seeds and classification by column symmetry}\label{sub:coverage}
Let $H_X$ and $H_Z$ denote the X and Z check matrices. A CSS code satisfies $H_XH_Z^{\mathsf T}=0$. We describe a logical support in the Tanner graph and start the search by fixing a subset of that support.

For distance verification assume that the code encodes $k>0$ logical qubits. A nontrivial X logical operator corresponds to a vector in $\ker H_Z\setminus\operatorname{row} H_X$~\cite[Sec.~V-A]{pp}~\cite[Appendix~B]{lee}. The row space represents X stabilizers. The support is the set of qubits with entry one, and its size is the weight. Write $d_X$ for the minimum such weight and $d_Z$ for its counterpart with X and Z exchanged. Every nontrivial logical operator has a nontrivial X or Z component of at most the same weight. Hence the minimum distance is $d=\min(d_X,d_Z)$.

Use $H=H_Z$ in the X sector and $H=H_X$ in the Z sector. The Tanner graph of $H$ joins qubits to the checks containing them~\cite[Sec.~II]{tanner}. Its girth is the length of a shortest cycle. A support has zero syndrome if it meets each check in an even number of qubits.

For a qubit permutation $\pi\in\mathfrak S(\mathcal Q)$, define $P_\pi$ by $P_\pi e_q=e_{\pi(q)}$ on the standard basis vectors $e_q$. We say that $\pi$ preserves the X and Z check sets separately if, after permuting the columns of both matrices by the same $\pi$, we can recover each matrix by reordering its rows. We call this property column symmetry. We write the automorphism group of the pair of matrices, consisting of all such column permutations, as follows, where $R_X$ and $R_Z$ range over row permutation matrices for $H_X$ and $H_Z$, respectively.
\begin{equation}\label{eq:pp-symmetry}
\operatorname{Aut}(H_X,H_Z):=
\left\{\pi\in\mathfrak S(\mathcal Q)\;\middle|\;
\begin{array}{@{}l@{}}
\exists\,R_X,R_Z\colon\\
R_X H_X P_\pi^{\mathsf T}=H_X,\\
R_Z H_Z P_\pi^{\mathsf T}=H_Z
\end{array}
\right\}.
\end{equation}
The row permutations for X and Z checks may differ. If an X check has support $\{q_1,\ldots,q_w\}$, then some X check must have support $\{\pi(q_1),\ldots,\pi(q_w)\}$. The same condition holds for Z checks.

\begin{definition}[Search seeds and their orbits]\label{def:seed}
In a search for a nontrivial logical operator of weight at most $W$, a seed specifies the qubits that its support must contain. Seeds related by a permutation in the chosen group belong to the same orbit. Formally, fix a nonempty seed $A\subseteq\mathcal Q$ and write $\mathbf{1}_S$ for the indicator vector of $S\subseteq\mathcal Q$. In the X sector we seek a support $S$ satisfying
\begin{equation}\label{eq:seed-target}
 A\subseteq S,\quad |S|\le W,\quad
 \mathbf{1}_S\in\ker H_Z\setminus\operatorname{row}H_X.
\end{equation}
For the Z sector, interchange $H_X$ and $H_Z$. For the orbit decomposition, choose a subgroup $\Gamma\leq\operatorname{Aut}(H_X,H_Z)\leq\mathfrak S(\mathcal Q)$ of column permutations satisfying the column symmetry condition~\eqref{eq:pp-symmetry}. Assume that the family $\mathcal A$ of seeds is closed under $\Gamma$. Write $\pi(A)=\{\pi(q)\mid q\in A\}$ and define equivalence by $A\sim_{\Gamma} B\iff \exists\,\pi\in \Gamma,\ B=\pi(A)$. The partition of $\mathcal A$ into equivalence classes is its orbit decomposition under $\Gamma$~\cite[Theorem~3.16(a)]{conrad}. We write $\mathcal A/\Gamma$ for the set of orbits. The equivalence class $[A]_{\Gamma}=\{\pi(A)\mid\pi\in \Gamma\}$ is the orbit of $A$. A seed chosen from this orbit is its representative.\qed
\end{definition}
The seed $A$ need not itself have zero syndrome. If $|A|>W$, no support satisfies the search condition~\eqref{eq:seed-target}. If $|A|\le W$, we may add at most $W-|A|$ qubits in the X sector to obtain a support satisfying every check of $H_Z$ and with indicator vector outside $\operatorname{row}H_X$.

Suppose no support containing $A$ satisfies the search condition~\eqref{eq:seed-target}. Which other seeds can we discard? Each $\pi\in\Gamma$ preserves weight, the zero-syndrome condition and the stabilizer row spaces. For $B=\pi(A)$, the map $S\mapsto\pi(S)$ thus pairs the supports satisfying the condition for $A$ bijectively with those for $B$. The same holds in the Z sector. Excluding such supports for one seed per orbit suffices for all seeds in $\mathcal A$~\cite[Supplement, Lemma P5]{hz}.

A seed of type $C_j$ consists of the $j$ qubits on a simple cycle of length $2j$~\cite[Supplement, Sec.~E.2]{hz}. Cycles with the same qubit set give one seed, regardless of their checks or traversal order. Distinct qubit sets can still belong to the same orbit if a single permutation in $\Gamma$ maps one set onto the other.

Taking every single qubit as a seed covers every nonempty support. Starting from a short cycle fixes several qubits at once, but too restrictive a choice of cycles may miss a support of interest. How long must the cycles be to cover all nontrivial logical supports of weight at most $W$?

\subsection{Choosing cycle lengths from the weight cutoff}\label{sub:cycles}
We look for cycles in the Tanner graph of $H_Z$ for the X sector and of $H_X$ for the Z sector. Every nontrivial logical support has zero syndrome under the corresponding matrix, so we first seek a condition that covers all nonempty zero-syndrome supports within the weight cutoff.

A short cycle provides a seed under the hypotheses of~\cite[Supplement, Sec.~E.2 and Lemma P15]{hz}. That lemma pairs qubits at each check to form a graph, assuming uniform column weight at least three and no Tanner 4-cycles. To obtain a coverage condition in terms of the minimum column weight, we apply the bipartite Moore bound~\cite[Corollary~1]{hoory} directly to the Tanner graph. For integers $J\ge2$ and $g\ge3$, define the Moore threshold
\begin{equation}\label{eq:moore}
 M(J,g)=\sum_{i=0}^{g-1}(J-1)^{\lfloor i/2\rfloor}.
\end{equation}
A lower bound of $W$ still permits supports of weight $W$. We therefore take the smallest $g\ge3$ for which the Moore threshold~\eqref{eq:moore} exceeds $W$.
\begin{corollary}[Search seeds determined by the weight cutoff]
The weight cutoff and lower bounds on column weight and girth determine which cycle lengths suffice for the search.\label{thm:seed} Formally, let $J,h\ge2$ be integers. Suppose that every column of the check matrix $H$ has weight at least $J$ and its Tanner graph has girth at least $2h$. For a positive integer $W$, define the cycle length cutoff $2\ell_W$ by
\begin{equation}\label{eq:cycle-cutoff}
 \ell_W:=\min\{\ell\in\mathbb Z\mid \ell\ge2,\ W<M(J,\ell+1)\}.
\end{equation}
Every nonempty zero-syndrome support of weight at most $W$ contains a seed of type $C_j$ for some $j$ satisfying
\begin{equation}\label{eq:seed-range}
 h\le j\le\min(\ell_W,W).
\end{equation}
If this range is empty, there is no nonempty zero-syndrome support of weight at most $W$.\qed
\end{corollary}
\noindent\textbf{Proof.}\quad Since $J\ge2$, we have $M(J,\ell+1)\ge\ell+1$, so the minimum in the cutoff formula~\eqref{eq:cycle-cutoff} exists. Let $S$ be a zero-syndrome support with $1\le |S|\le W$, and let $G_S$ be the subgraph of the Tanner graph induced by $S$ and all its neighboring checks. Each qubit has degree at least $J$. Since the syndrome is zero, each check has positive even degree and hence degree at least two.

Suppose $G_S$ contains no simple cycle of length at most $2\ell_W$. Since $G_S$ is bipartite, its girth is then at least $2(\ell_W+1)$. The average degrees on the qubit and check sides are at least $J$ and two, respectively. Applying the bipartite Moore bound~\cite[Corollary~1]{hoory} to the qubit side gives
\[
 |S|\ge M(J,\ell_W+1)>W,
\]
contradicting $|S|\le W$. Thus $G_S$ contains a simple cycle of length $2j\le2\ell_W$. The girth assumption gives $j\ge h$. The $j$ qubits on the cycle are distinct and belong to $S$, so $j\le |S|\le W$. They form a seed of type $C_j$ with $j$ in the range~\eqref{eq:seed-range}. If this range is empty, no such $S$ exists.\qed

In each sector, specify lower bounds $J$ on column weight and $2h$ on girth, and an upper bound $W$ on the weight to be searched. By Corollary~\ref{thm:seed} we need only consider the sizes in~\eqref{eq:seed-range}. For each such $j$, enumerate the simple cycles of length $2j$ to form the seed family $\mathcal A$ of Definition~\ref{def:seed} as follows.
\[
\begin{aligned}
 \mathcal A_j&:=\{A\subseteq\mathcal Q\mid A\text{ is a seed of type }C_j\},\\
 \mathcal A&:=\bigcup_{j=h}^{\min(\ell_W,W)}\mathcal A_j .
\end{aligned}
\]
Every nontrivial logical support of weight at most $W$ contains some $A\in\mathcal A$. Each search can thus start with at least $h$ qubits fixed in the support. When we find a zero-syndrome support, the row-space test in the search condition~\eqref{eq:seed-target} excludes stabilizers.

Consider the column permutation group $\Gamma\leq\operatorname{Aut}(H_X,H_Z)$ chosen in Definition~\ref{def:seed}. By the column symmetry condition~\eqref{eq:pp-symmetry}, each $\pi\in\Gamma$ together with the corresponding row permutation defines an automorphism of the Tanner graph of $H$. It maps a simple cycle of length $2j$ to a simple cycle of the same length and thus maps a seed of type $C_j$ to another seed of that type. Hence each $\mathcal A_j$ is closed under the action of $\Gamma$.

Seeds of different sizes lie in different orbits. Thus the number of representatives to check in one sector is
\[
 |\mathcal A/\Gamma|=\sum_{j=h}^{\min(\ell_W,W)}|\mathcal A_j/\Gamma|.
\]
In the X sector, $d_X>W$ holds if and only if no support satisfies the search condition~\eqref{eq:seed-target} for any representative. Establishing $d_Z>W$ in the same way gives $d=\min(d_X,d_Z)\ge W+1$.

\begin{example}[Choosing cycle lengths for a distance bound]\label{ex:cycle-lengths}
In our length-3,684 code of Section~\ref{sub:cpm-results}, the row spaces of both check matrices contain the all-ones vector. Both kernels therefore contain only even-weight vectors, so $W=34$ suffices to prove $d\ge36$. The column weight and girth give $J=4$ and $h=4$. Since $M(4,6)=26\le34<M(4,7)=53$, the cutoff formula~\eqref{eq:cycle-cutoff} gives $\ell_{34}=6$. The range of seed sizes~\eqref{eq:seed-range} is $4\le j\le6$, so cycles of lengths 8, 10 and 12 suffice.\qed
\end{example}

\section{Constructing CPM--PP codes with a cyclic shift of block columns}\label{sec:en:3}
Section~\ref{sec:en:2} showed how to use the column symmetries of a given code to verify distance from one representative per seed orbit. We now choose the column permutations first. How can we assign the CPM shifts so that the permutations preserve both check sets and the X and Z checks commute? Once we specify lower bounds on column weight and girth and the weight cutoff $W$, Corollary~\ref{thm:seed} gives the range of seed sizes before we construct the check matrices. We first choose a column permutation group $\Gamma$ that gives large orbits of $j$-qubit sets for each $j$ in this range. We then construct $H_X,H_Z$ to satisfy $H_XH_Z^{\mathsf T}=0$ and the column symmetry condition~\eqref{eq:pp-symmetry} for each generator of $\Gamma$.

In a CPM--PP code a qubit is specified by its block column and its index within that column. Advancing the index by the same amount in every column, with wraparound, gives a within-column translation. This leaves the set of block columns occupied by a seed unchanged. We therefore split the columns into two halves, advance the columns cyclically by one position in each half and multiply all indices within columns by the same scalar. Adding this scaled cyclic shift $\gamma$ to the generators of $\Gamma$ lets one representative cover seeds in different block columns when the shift relates them.

Sections~\ref{sub:halves} and~\ref{sub:pp-cycle} distinguish the searches saved by translations from those saved by cycling the block columns. Section~\ref{sub:criterion} derives a condition on the shifts for a symmetry preserving each block row. Section~\ref{sub:pairs} constructs arrays satisfying this condition and orthogonality. Section~\ref{sub:period} bounds the number of representatives in terms of the period. Section~\ref{sub:pp-candidates} uses the bounds to select the period.

\subsection{Translations of seeds within block columns of CPM--PP codes}\label{sub:halves}
The shift in each block determines which checks meet each qubit. We use this description to show that within-column translations preserve the check sets.

Let $P=p$ for an odd prime $p$, and let $L=2m$ for an integer $m\ge2$. For $s\in\mathbb F_p$, the $p\times p$ circulant permutation matrix (CPM) $C(s)$ has its unique one in column $u$ in row $u+s$. Indices lie in $\mathbb F_p$, with arithmetic modulo $p$.

Write $s^X_{i,l}$ and $s^Z_{i',l}$ for the shifts in block column $l$ of X block row $i$ and Z block row $i'$, respectively, where $0\le i,i'<J$ and $0\le l<L$. Replacing each entry $s$ of the $J\times L$ arrays $S_X=(s^X_{i,l})$ and $S_Z=(s^Z_{i',l})$ by $C(s)$ gives the binary check matrices
\[
 H_X=\bigl(C(s^X_{i,l})\bigr)_{i,l},\qquad
 H_Z=\bigl(C(s^Z_{i',l})\bigr)_{i',l}.
\]
Both matrices have size $Jp\times Lp$. We abbreviate X and Z block rows to X and Z rows. In block column $l$, qubit $u$ meets check $u+s^X_{i,l}$ in X row $i$ and check $u+s^Z_{i',l}$ in Z row $i'$.

For row pair $(i,i')$, a path from X check $r$ through block column $l$ goes through qubit $u=r-s^X_{i,l}$ to Z check $r+\Delta_{ii'}(l)$. Here $\Delta_{ii'}(l):=s^Z_{i',l}-s^X_{i,l}$ is the difference of the two shifts.

\begin{definition}[CPM--PP codes]\label{def:cpm}
In a CPM--PP code we can pair columns with equal shift differences for each X--Z row pair~\cite[Sec.~II-A, Eq.~(1), and Secs.~II-B and~II-C]{pp}~\cite[Sec.~III, Definition~1]{lee}. Formally, for every row pair $(i,i')$ there exists a partition $\mathcal P_{ii'}$ of all block columns into pairs satisfying the pairing condition
\begin{equation}\label{eq:cpm-pair}
 \Delta_{ii'}(l)=\Delta_{ii'}(l')\qquad(\{l,l'\}\in\mathcal P_{ii'}).
\end{equation}
The pairing may depend on the row pair.\qed
\end{definition}
Both columns of a pair lead from the same X check to the same Z check. Hence the qubits shared by two checks occur in pairs, giving $H_XH_Z^{\mathsf T}=0$. The length is $Lp$, the row weight is $L$ and the column weight is $J$.

Let $\mathcal B=\{0,\ldots,2m-1\}$ index the block columns. The qubit index set is $\mathcal Q=\mathcal B\times\mathbb F_p$.

\begin{definition}[Within-column translation symmetry]\label{def:pp-ops}
A code has within-column translation symmetry if translating the indices by the same amount within all block columns can be undone by reordering the X and Z checks separately. Formally, define the within-column translation $\tau_c$ and the translation group $T$ by
\[
 \tau_c(l,u)=(l,u+c),\qquad
 T=\{\tau_c\mid c\in\mathbb F_p\}\leq\mathfrak S(\mathcal Q).
\]
The code has within-column translation symmetry if $T\leq\operatorname{Aut}(H_X,H_Z)$, that is, if every $\pi\in T$ satisfies the column symmetry condition~\eqref{eq:pp-symmetry}.\qed
\end{definition}
The translation group $T$ lets us choose any qubit of a seed and move its index within its block column to zero. Adding the same value to every other index preserves all index differences and leaves the block columns fixed. For single-qubit seeds, for example, it suffices in each sector to search from the $2m$ representatives $\{(l,0)\}$, one per block column, out of $2mp$ possible seeds.

Every CPM--PP code in Definition~\ref{def:cpm} has within-column translation symmetry~\cite[Proposition~4]{pp}~\cite[Appendix~B]{lee}. In $C(s)$, qubit $u$ meets check $r=u+s$. Translating $u$ to $u+c$ by $\tau_c$ changes the check index to
\[
 (u+c)+s=(u+s)+c=r+c.
\]
Thus for $\pi=\tau_c$ the check permutation $r\mapsto r+c$ in every block row satisfies the column symmetry condition~\eqref{eq:pp-symmetry} for any shifts. This argument does not use the pairing condition~\eqref{eq:cpm-pair}.

\subsection{Symmetry under a cyclic shift of block columns}\label{sub:pp-cycle}
Since $\tau_c$ fixes the block column $l$, we need a second permutation to map seeds between block columns. Let the left and right halves have index sets
\[
 \mathcal B_{\mathrm L}=\{0,\ldots,m-1\},\qquad
 \mathcal B_{\mathrm R}=\{m,\ldots,2m-1\}.
\]
Choose a multiplier $\mu\in\mathbb F_p^\times$ of order $m$.

\begin{definition}[Scaled cyclic shift symmetry]\label{def:pp-sym}
A code has scaled cyclic shift symmetry if advancing each block column cyclically within its half and multiplying the index within each column by $\mu$ can be undone by reordering the X and Z checks separately. Formally, for $t\in\mathcal B_{\mathrm L}$ and $(l,u)\in\mathcal Q$, define the block-column shift $\rho\in\mathfrak S(\mathcal B)$ and the scaled cyclic shift $\gamma\in\mathfrak S(\mathcal Q)$ by
\[
 \begin{aligned}
 \rho(t)&=(t+1)\bmod m,\\
 \rho(m+t)&=m+((t+1)\bmod m),\\
 \gamma(l,u)&=(\rho(l),\mu u).
 \end{aligned}
\]
We say that the code has scaled cyclic shift symmetry if $\gamma\in\operatorname{Aut}(H_X,H_Z)$, or equivalently, if the column symmetry condition~\eqref{eq:pp-symmetry} holds for $\pi=\gamma$.\qed
\end{definition}
The pairing condition~\eqref{eq:cpm-pair} alone does not guarantee scaled cyclic shift symmetry. In Algorithm~\ref{alg:build}, Step~3 chooses $\mu$ of order $m$ and Step~4 solves the slope condition~\eqref{eq:slope} for orthogonality. Step~5 generates both arrays to satisfy the shift recurrence~\eqref{eq:cpm-rec} of Theorem~\ref{thm:cpm} with $\eta=0$, ensuring that $\gamma$ preserves the check sets.

The seeds obtained from a seed by within-column translations form its translation orbit. In Step~2 of Algorithm~\ref{alg:distance}, the cyclic group $\langle\gamma\rangle$ acts on the set of translation orbits. For single-qubit seeds, $\gamma(l,0)=(\rho(l),0)$ leaves just two representatives in each sector, $\{(0,0)\}$ on the left and $\{(m,0)\}$ on the right.

For short-cycle seeds, how many representatives can we save by adding the scaled cyclic shift? Let $\Gamma=\langle T,\gamma\rangle$ be the group generated by the within-column translations and the scaled cyclic shift. When a $\Gamma$-orbit contains several translation orbits, we need only one of their representatives.

\begin{example}[Seed orbits under translations and the scaled cyclic shift]
Consider an X-sector seed on a cycle of length 10 in the length-3,684 code of Example~\ref{ex:cycle-lengths}.\label{ex:seed-orbit} Here $p=307$, $m=6$ and $\mu=18$. The translation $\tau_1$ of Definition~\ref{def:pp-ops} adds one to the index in every block column and generates $T$. The scaled cyclic shift $\gamma$ of Definition~\ref{def:pp-sym} cycles each half of six columns one position to the right and multiplies the indices within columns by 18 modulo 307. Both operations preserve the X and Z check sets separately.

Listing the qubits of a seed $A$ and its image $\gamma A$ in cycle order in the Tanner graph of $H_Z$ gives
\[
 \begin{aligned}
 A        &=\{(0,0),(2,5),(7,5),(5,0),(11,0)\},\\
 \gamma A &=\{(1,0),(3,90),(8,90),(0,0),(6,0)\}.
 \end{aligned}
\]
Translations leave the pair $\{7,11\}$ of occupied columns in the right half unchanged. The scaled cyclic shift sends this pair to $\{6,8\}$, and the pair first returns after six shifts. The indices also return since $18^6\equiv1\pmod{307}$.

Adding one before the shift is equivalent to adding 18 afterward. We can therefore collect all translations at the end. The orbit $[A]_\Gamma$ consists of six translation orbits. Each has 307 seeds because $A$ contains at most one qubit per column. The search used $\gamma A$ as the representative of these $6\cdot307=1{,}842$ seeds~\cite{appendixdata}.\qed
\end{example}

In Example~\ref{ex:seed-orbit}, the seed first returns to its translation orbit after six shifts. When several qubits move together, a seed may return before the columns complete a full cycle. Theorem~\ref{thm:orbits} bounds the reduction in that case.

\subsection{Criterion for scaled cyclic shift symmetry preserving each block row}\label{sub:criterion}
We derive a test for scaled cyclic shift symmetry of a CPM array from Definition~\ref{def:pp-sym}. Let $\mathcal R(H)$ be the multiset of row supports of a check matrix $H$. Permuting columns by $\gamma$ sends each support $S$ to $\gamma(S)$. A row permutation restores the matrix exactly when each support retains its multiplicity, since we can then match rows with equal supports. Thus the column symmetry condition~\eqref{eq:pp-symmetry} for $\pi=\gamma$ is equivalent to the row support condition
\begin{equation}\label{eq:row-support}
 \gamma\mathcal R(H_X)=\mathcal R(H_X),\qquad
 \gamma\mathcal R(H_Z)=\mathcal R(H_Z).
\end{equation}
The row support condition~\eqref{eq:row-support} allows permutations that mix block rows. Here we require each block row to be preserved.

Fix a block row. Define its shift $s_l\in\mathbb F_p$ in column $l$ by
\[
 s_l:=
 \begin{cases}
 s^X_{i,l} & \text{for X row $i$},\\
 s^Z_{i',l} & \text{for Z row $i'$}
 \end{cases}
 \qquad(l\in\mathcal B).
\]
In block column $l$ of this row, the CPM $C(s_l)$ connects qubit $u$ to check $u+s_l$.

\begin{theorem}[Scaled cyclic shift symmetry of CPM arrays]\label{thm:cpm}
Scaled cyclic shift symmetry can be realized within each block row exactly when the shifts in that row obey a common recurrence. Formally, row permutations preserving each block row and satisfying the column symmetry condition~\eqref{eq:pp-symmetry} exist for $\pi=\gamma$ if and only if for each X and Z row there exists $\eta\in\mathbb F_p$ such that
\begin{equation}\label{eq:cpm-rec}
 s_{\rho(l)}=\mu s_l+\eta\qquad(l\in\mathcal B).
\end{equation}
The constant $\eta$ may vary between rows.\qed
\end{theorem}
\noindent\textbf{Proof.}\quad Let $r=u+s_l$ be the check index. Under the scaled cyclic shift $\gamma$, the new index is
\[
 \mu u+s_{\rho(l)}=\mu r+(s_{\rho(l)}-\mu s_l).
\]
Since $r$ ranges over $\mathbb F_p$ in every column, its image is independent of the column exactly when the parenthesized difference is constant. Calling this constant $\eta$ gives the shift recurrence~\eqref{eq:cpm-rec}. Conversely, $r\mapsto\mu r+\eta$ then permutes the checks in the same way in every column.\qed

The shift recurrence~\eqref{eq:cpm-rec} multiplies the current shift by $\mu$ and adds $\eta$ at each step. Within a row, the same $\eta$ applies to both halves, including the step back to the first column. When every X and Z row satisfies this condition, we can skip the shifted seed $\gamma A$ if no support satisfies the search condition~\eqref{eq:seed-target} for $A$. In Section~\ref{sub:pairs} we relabel the checks to set $\eta=0$ and choose initial shifts for the two halves that satisfy the pairing condition.

\subsection{Constructing CPM--PP codes from the slope condition}\label{sub:pairs}
We simplify the shift recurrence~\eqref{eq:cpm-rec} of Theorem~\ref{thm:cpm}. Relabeling the checks in a row by $r\mapsto r+b$ replaces $s_l$ by $s_l+b$ and the constant term by $\eta+(1-\mu)b$. Since $\mu$ has order $m\ge2$, choosing $b=\eta/(\mu-1)$ eliminates the constant term. For each row pair the shift differences change by the same constant in all columns, preserving the pairing condition~\eqref{eq:cpm-pair}.

Split $S_X$ and $S_Z$ into two halves of $m$ columns each. Columns $0$ and $m$ start the left and right halves. The initial shifts are $s^X_{i,0},s^X_{i,m}$ for X row $i$ and $s^Z_{i',0},s^Z_{i',m}$ for Z row $i'$. Each step to the right within a half multiplies the shift by $\mu$. For $0\le t<m$, the cyclic generation rule in the two-branch construction~\cite[Definition~1, Eqs.~(3) and~(4)]{two} takes the form
\begin{equation}\label{eq:cpm-row}
\begin{aligned}
 s^X_{i,t}&=\mu^t s^X_{i,0},&
 s^X_{i,m+t}&=\mu^t s^X_{i,m},\\
 s^Z_{i',t}&=\mu^t s^Z_{i',0},&
 s^Z_{i',m+t}&=\mu^t s^Z_{i',m}.
\end{aligned}
\end{equation}
For each row pair $(i,i')$, choose a column-pair offset $0\le\delta_{ii'}<m$ and pair right column $m+t$ with left column $(t+\delta_{ii'})\bmod m$. By the CPM generation rule~\eqref{eq:cpm-row}, the shift differences are $\mu^t(s^Z_{i',m}-s^X_{i,m})$ on the right and $\mu^{t+\delta_{ii'}}(s^Z_{i',0}-s^X_{i,0})$ on the left. Since $\mu^m=1$, the latter expression also holds after wraparound. Canceling $\mu^t$ reduces the pairing condition~\eqref{eq:cpm-pair} for these pairs to the following slope condition~\cite[Theorem~2]{two}, where we assume $s^Z_{i',0}\ne s^X_{i,0}$.
\begin{equation}\label{eq:slope}
 s^Z_{i',m}-s^X_{i,m}=\mu^{\delta_{ii'}}(s^Z_{i',0}-s^X_{i,0}).
\end{equation}
The two conditions serve different purposes. The slope condition~\eqref{eq:slope} for every row pair ensures the pairing condition~\eqref{eq:cpm-pair} and hence $H_XH_Z^{\mathsf T}=0$. The CPM generation rule~\eqref{eq:cpm-row} satisfies the shift recurrence~\eqref{eq:cpm-rec} even at wraparound because $\mu^m=1$. By Theorem~\ref{thm:cpm}, we can therefore use the scaled cyclic shift symmetry of Definition~\ref{def:pp-sym} to verify the distance of the resulting CPM--PP code.

\begin{example}[Construction and column symmetry of a length-584 CPM--PP code]\label{ex:cpm-array}
Take $J=3$, $L=2m=8$ and $p=73$~\cite{appendixdata}. Since $27^2\equiv-1\pmod{73}$, the multiplier $\mu=27$ has order four. The cyclic generation rule~\eqref{eq:cpm-row} gives the arrays in Figure~\ref{fig:cpm-cycle}.
\begin{figure}[!htbp]
\centering
\newcommand{\shiftcycle}[7]{%
 \begin{scope}[shift={(#1,#2)},color=#3]
  \foreach \col/\val in {0/#4,1/#5,2/#6,3/#7}{
   \node[inner sep=1pt,minimum width=4.7mm,text=black] (u\col) at (\col,0) {$\val$};
  }
  \foreach \from/\dest in {0/1,1/2,2/3}{
   \draw[shiftarrow] (u\from.east) -- node[above,inner sep=.6pt,font=\tiny] {$\times27$} (u\dest.west);
  }
  \draw[shiftarrow,rounded corners=2pt] (u3.south) -- (3,-.37) -- node[fill=white,inner sep=.6pt,font=\tiny] {$\times27$} (0,-.37) -- (u0.south);
 \end{scope}}
\begin{tikzpicture}[x=17mm,y=11mm,shiftarrow/.style={line width=.45pt,-{Stealth[length=1.55mm,width=1.25mm]}}]
\foreach \base/\side in {0/X,-3.15/Z}{
 \begin{scope}[shift={(0,\base)}]
 \node[anchor=east] at (-.33,-1.15) {$S_{\side}=$};
 \draw (.0-.20,.23) -- (-.31,.23) -- (-.31,-2.54) -- (-.20,-2.54);
 \draw (7.20,.23) -- (7.31,.23) -- (7.31,-2.54) -- (7.20,-2.54);
 \draw[black!55] (3.5,.23) -- (3.5,-2.54);
 \end{scope}
}
\shiftcycle{0}{0.0}{firstHalf}{0}{0}{0}{0}
\shiftcycle{4}{0.0}{secondHalf}{0}{0}{0}{0}
\shiftcycle{0}{-0.95}{firstHalf}{1}{27}{72}{46}
\shiftcycle{4}{-0.95}{secondHalf}{15}{40}{58}{33}
\shiftcycle{0}{-1.9}{firstHalf}{30}{7}{43}{66}
\shiftcycle{4}{-1.9}{secondHalf}{34}{42}{39}{31}
\shiftcycle{0}{-3.15}{firstHalf}{17}{21}{56}{52}
\shiftcycle{4}{-3.15}{secondHalf}{21}{56}{52}{17}
\shiftcycle{0}{-4.1}{firstHalf}{36}{23}{37}{50}
\shiftcycle{4}{-4.1}{secondHalf}{50}{36}{23}{37}
\shiftcycle{0}{-5.05}{firstHalf}{51}{63}{22}{10}
\shiftcycle{4}{-5.05}{secondHalf}{51}{63}{22}{10}
\end{tikzpicture}
\caption{Shift arrays $S_X,S_Z$ of the CPM--PP code. In each half, left (blue) and right (orange), follow the arrows to multiply the shifts by 27 modulo 73. The arrow below each row returns from its last column to its first.}\label{fig:cpm-cycle}
\end{figure}
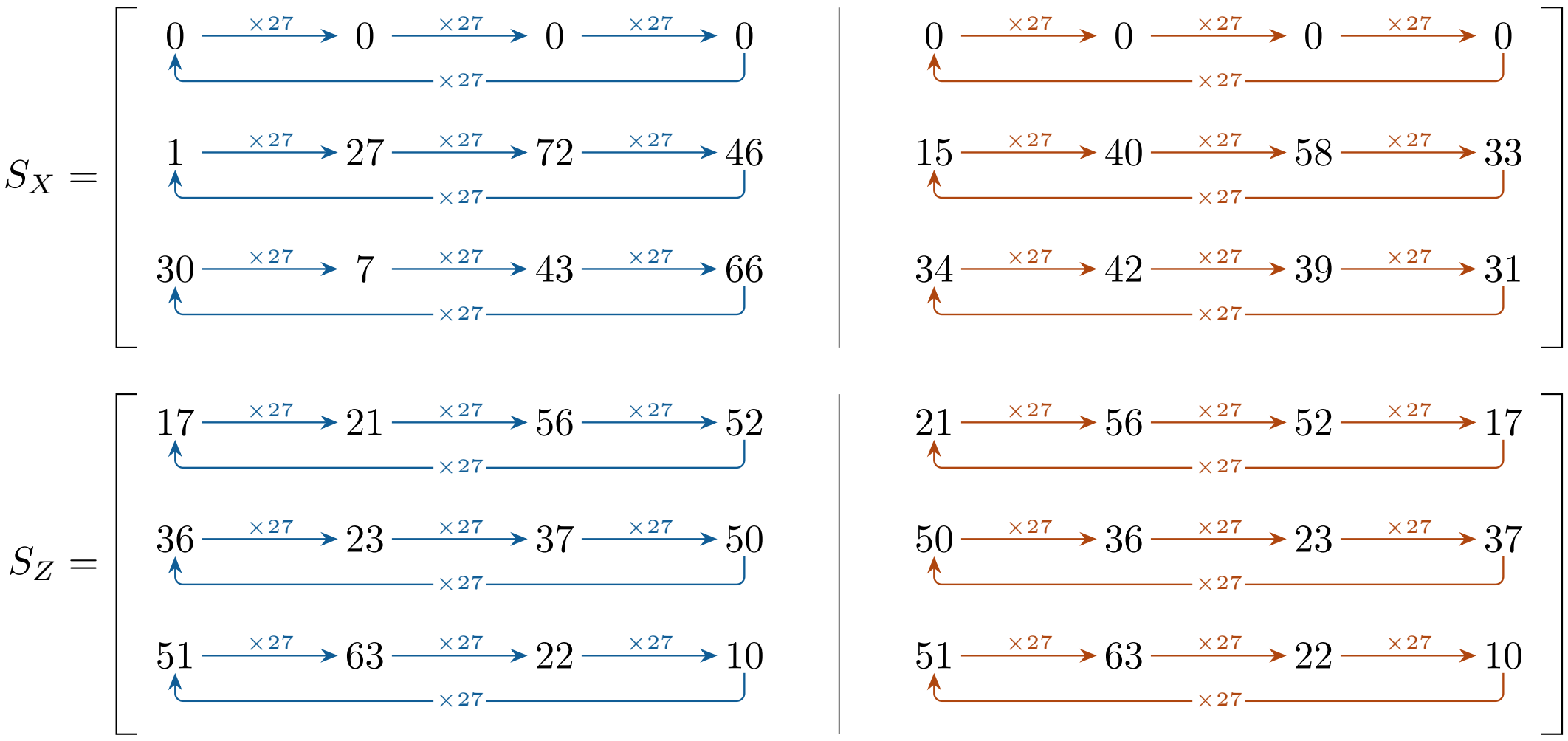

Replacing each entry $s$ by $C(s)$ gives two $219\times584$ check matrices $H_X,H_Z$. We verify the criterion in Theorem~\ref{thm:cpm}. In X row 1, for example, the shifts are $1,27,72,46$ in the left half and $15,40,58,33$ in the right half. Each step multiplies the shift by 27 modulo 73. This also holds at wraparound since $27\cdot46\equiv1$ and $27\cdot33\equiv15\pmod{73}$.

More generally, fix any of the six X and Z rows and let $s$ be the first shift in either half. By the CPM generation rule~\eqref{eq:cpm-row}, the shifts in that half are $s,27s,27^2s,27^3s$. Since $27^4\equiv1\pmod{73}$, multiplying the last shift by 27 returns us to $s$. Thus $s_{\rho(l)}=27s_l$ in every column of every row, so the shift recurrence~\eqref{eq:cpm-rec} holds with $\mu=27$ and $\eta=0$. Theorem~\ref{thm:cpm} gives the scaled cyclic shift symmetry of Definition~\ref{def:pp-sym} with row permutations preserving each block row. Indeed, the translation $\tau_c$ sends check index $r$ to $r+c$, and the scaled cyclic shift $\gamma$ sends it to $27r$.

The following offset matrix, with X rows and Z columns, satisfies the slope condition~\eqref{eq:slope} for all nine row pairs.
\[
(\delta_{ii'})=
\begin{pmatrix}1&3&0\\3&0&1\\0&1&3\end{pmatrix}.
\]
For row pair $(0,0)$, the initial shifts in the left and right halves are $(0,0)$ in the X row and $(17,21)$ in the Z row. With $\delta_{00}=1$, the slope condition~\eqref{eq:slope} reads $21-0\equiv27(17-0)\pmod{73}$. The shift differences in right columns $4,5,6,7$ are $21,56,52,17$, respectively, in the same order as in left columns $1,2,3,0$. In particular, both column 4 and column 1 lead from X check $r$ to Z check $r+21$. The scaled cyclic shift $\gamma$ takes this column pair $(4,1)$ to the next pair $(5,2)$.

Consider the two actions on single-qubit seeds. The 584 seeds form eight $T$-orbits of size 73, with representative $\{(l,0)\}$ in each block column. Since $\gamma(l,0)=(\rho(l),0)$, the action of $\langle\gamma\rangle$ on these eight orbits gives two orbits of size four, one per half. Thus it suffices to search from $\{(0,0)\}$ and $\{(4,0)\}$.\qed
\end{example}

\subsection{Bounding the number of representatives from the period}\label{sub:period}
Consider a CPM--PP code with the scaled cyclic shift symmetry of Definition~\ref{def:pp-sym}. Let $\Gamma=\langle T,\gamma\rangle$ be the group generated by the translation group $T$ of Definition~\ref{def:pp-ops} and the scaled cyclic shift $\gamma$. To decompose the seeds into $\Gamma$-orbits, we use the conjugation relation for translations~\eqref{eq:conjugation} and the periodicity relation~\eqref{eq:periodicity}.
\begin{align}
 \gamma\tau_c\gamma^{-1}&=\tau_{\mu c}\quad(c\in\mathbb F_p),\label{eq:conjugation}\\
 \gamma^m&=\mathrm{id}.\label{eq:periodicity}
\end{align}
Indeed, $\mu(u+c)=\mu u+\mu c$, so translating by $c$ before the shift is equivalent to translating by $\mu c$ afterwards. Also, $\rho^m=\mathrm{id}$ and $\mu^m=1$ return every qubit to its original position after $m$ shifts.

Fix the X or Z sector and let $\mathcal A_j$ be the family of seeds of size $j$. We carry out the orbit decomposition of Definition~\ref{def:seed} in two stages.
\[
 \mathcal A_j \longrightarrow \mathcal A_j/T
 \longrightarrow (\mathcal A_j/T)/\langle\gamma\rangle .
\]
The first map sends a seed $A$ to its translation orbit $[A]_T$. The second sends $[A]_T$ to its orbit under the action of $\langle\gamma\rangle$ given by $[A]_T\mapsto[\gamma A]_T$. We also write $[S]_T$ for the translation orbit of an arbitrary support $S$.

By column symmetry~\eqref{eq:pp-symmetry}, $\Gamma$ preserves Tanner cycle lengths and hence acts on seeds of type $C_j$. By conjugation~\eqref{eq:conjugation}, every element of $\Gamma$ has the form $\tau_c\gamma^a$. Thus $A$ and $B$ lie in the same $\Gamma$-orbit if and only if $[B]_T=[\gamma^a A]_T$ for some $a$. The orbits obtained in the second stage therefore correspond bijectively to the $\Gamma$-orbits of seeds.

Translations preserve the qubit count in each block column. The cyclic action on multisets of column indices~\cite[Theorem~1.1(a)]{rsw} thus gives a necessary condition for a power of $\gamma$ to return $S$ to its translation orbit.

\begin{theorem}[Orbit sizes for the cyclic action on translation orbits]\label{thm:orbits}
Dividing the period by its greatest common divisor with the support size gives a lower bound on the number of translation orbits in each $\Gamma$-orbit. If the period and the support size are coprime, this number equals the period. Formally, let $T$ be the group of within-column translations in Definition~\ref{def:pp-ops}. For a support $S$ of size $j$, the orbit of $[S]_T$ under the scaled cyclic shift $\gamma$ has size $m/b$ for some $b\mid\gcd(m,j)$. Its size is at least $m/\gcd(m,j)$ and equals $m$ when $m$ and $j$ are coprime.\qed
\end{theorem}
\noindent\textbf{Proof.}\quad We first show that the action is independent of the representative of a translation orbit. If $S'=\tau_c S$, applying the conjugation relation for translations~\eqref{eq:conjugation} repeatedly gives
\[
 \gamma^a S'=\tau_{\mu^a c}\gamma^a S\qquad(a\ge0).
\]
Thus $[\gamma^a S']_T=[\gamma^a S]_T$. By the periodicity relation~\eqref{eq:periodicity}, this image depends only on $a$ modulo $m$. Addition of exponents corresponds to composition, and exponent zero gives the identity. Hence $C=\mathbb Z/m\mathbb Z$ acts on the set of translation orbits by $a\cdot[S]_T=[\gamma^a S]_T$.

Let $B=\{a\in C\mid \gamma^a S\in[S]_T\}$ be the stabilizer of $[S]_T$ and put $b=|B|$. Since $B$ is a subgroup of $C$, we have $b\mid m$. An element $a\in B$ need not satisfy $\gamma^a S=S$. We therefore count the qubits in each block column $l$ by
\[
 n_l(S)=|\{u\in\mathbb F_p\mid(l,u)\in S\}|.
\]
The permutation $\gamma^a$ maps column $l$ bijectively onto column $\rho^a(l)$. Also, $\gamma^a S$ is a translate of $S$, and translations fix each block column setwise. Thus
\[
 n_l(S)=n_{\rho^a(l)}(\gamma^a S)=n_{\rho^a(l)}(S).
\]
Since $\rho$ is an $m$-cycle on each half, $\rho^a(l)=l$ holds only for $a=0$ in $C$. Every $B$-orbit of columns therefore contains exactly $b$ columns. Let $I$ contain one column from each such orbit. The counts are constant on each orbit, so
\[
 j=|S|=\sum_{l\in\mathcal B}n_l(S)=b\sum_{l\in I}n_l(S).
\]
Hence $b\mid j$ as well. By the orbit--stabilizer theorem~\cite[Theorem~3.16(c)]{conrad}, the orbit of $[S]_T$ has size $|C|/|B|=m/b$. Since $b\mid\gcd(m,j)$, this size is at least $m/\gcd(m,j)$. When $\gcd(m,j)=1$, we have $b=1$ and the size is $m$.\qed

This orbit size counts the $T$-orbits in a single $\Gamma$-orbit. When $m$ and $j$ are coprime, each $\Gamma$-orbit consists of $m$ distinct $T$-orbits, and one seed from any of them suffices for the search.

Let $N_j$ count the $T$-orbits of size-$j$ seeds and $R_j$ their $\Gamma$-orbits. The two stages give
\[
 N_j=|\mathcal A_j/T|,\qquad
 R_j=|\mathcal A_j/\Gamma|=|(\mathcal A_j/T)/\langle\gamma\rangle|.
\]
Selecting one representative per $\Gamma$-orbit leaves $R_j$ seeds from which to search. By Theorem~\ref{thm:orbits}, each $\Gamma$-orbit contains between $m/\gcd(m,j)$ and $m$ translation orbits, giving the following bounds on the orbit count.
\begin{equation}\label{eq:seed-count}
 \frac{N_j}{m}\le R_j\le\frac{\gcd(m,j)}{m}N_j.
\end{equation}
We can estimate the reduction before constructing the matrices. If $N_j>0$, the orbit count bounds~\eqref{eq:seed-count} give $R_j/N_j\le\gcd(m,j)/m$.

\begin{example}[Period and number of representatives]\label{ex:orbit-count}
The seed sizes $4,5,6$ in Example~\ref{ex:cycle-lengths} are all coprime to 7. Thus for period $m=7$, Theorem~\ref{thm:orbits} shows that each $\Gamma$-orbit consists of exactly seven translation orbits, giving $R_j=N_j/7$ for all three sizes. With $m=6$ we obtain $R_5=N_5/6$, but the bounds alone do not determine the exact counts for $j=4,6$.

The length-3,684 code of Example~\ref{ex:seed-orbit} has $m=6$. For X seeds of size five, $N_5=12{,}306$ translation orbits leave $R_5=2{,}051$ representatives. Table~\ref{tab:seeds} includes the counts for sizes four and six obtained by direct enumeration.\qed

\end{example}

\subsection{Choosing the period and constructing codes for distance verification}\label{sub:pp-candidates}
When choosing the period $m$, we combine the orbit count bounds~\eqref{eq:seed-count} with the constraint on the row weight $L=2m$. A small ratio $R_j/N_j$ can still leave many representatives if the constructed code has a large $N_j$. The number of branches also varies from one representative to another, so the ratio of orbit counts alone does not determine the speedup.

After choosing the period we solve the slope condition~\eqref{eq:slope} for the initial shifts. A distance upper bound below the target rules out that choice of initial shifts before we expand the check matrices. A classical code whose check matrix is a $J\times L$ array of pairwise commuting permutation matrices has minimum distance at most $(J+1)!$ for $L>J$~\cite[Sec.~2.3, Theorem~2]{md}~\cite{sv}. For a quantum code we must also show that a resulting zero-syndrome vector lies outside the stabilizer row space. For $L>2J$, adapting the cofactor argument in~\cite[Sec.~V-B, Theorem~3]{pp}~\cite[Appendix~A]{lee} without assuming maximal rank for either check matrix gives $d\le(J+1)!$ (see the \href{https://github.com/kasaikenta/ogawa-kasai-short-cycle-data/blob/70de57a19002c7bbb875a8bf873ef626744f7ceb/checks/distance-bounds.md}{proof} in~\cite{appendixdata}).

In the CPM generation rule~\eqref{eq:cpm-row}, let $J=4$ and $L=10$. Assume $s^Z_{i',0}\ne s^X_{i,0}$ for each X--Z row pair. If neither Tanner graph has a 4-cycle, then $d\le10$ (see the \href{https://github.com/kasaikenta/ogawa-kasai-short-cycle-data/blob/70de57a19002c7bbb875a8bf873ef626744f7ceb/checks/offsets/proof.md}{proof} in~\cite{appendixdata}).

\noindent\paperlabel{alg:build}{1}Algorithm 1 constructs candidate CPM--PP codes for a target distance $D\ge4$, column weight $J\ge2$ and minimum girth $2h\ge6$. We first select the period $m$ and then construct both check matrices to preserve the prescribed cyclic shift.
\begin{alglist}
\item In either check matrix, the checks in one block row partition the qubits. Their sum is the all-ones vector, so both kernels contain only even-weight vectors~\cite[Supplement, Lemma P4]{hz}. Let $W$ be the largest even integer below $D$.
\item Use $J,h,W$ in Corollary~\ref{thm:seed} to determine the range of seed sizes~\eqref{eq:seed-range}. For each $j$ in this range, compare the upper bounds $\gcd(m,j)/m$ on $R_j/N_j$ for $N_j>0$ in~\eqref{eq:seed-count}. Choose a period $m$ for which these bounds are small. If the range is empty, any $m\ge2$ is admissible for this step. In either case, a prescribed row weight $L$ fixes $m=L/2$.
\item Choose an odd prime $p$ with $m\mid p-1$. Choose an element $\mu$ of order $m$ in $\mathbb F_p^\times$.
\item Specify the column-pair offsets $\delta_{ii'}$ and solve the slope condition~\eqref{eq:slope} jointly over all row pairs for $s^X_{i,0},s^X_{i,m},s^Z_{i',0},s^Z_{i',m}$. Discard the initial shifts if $s^Z_{i',0}=s^X_{i,0}$ for any pair or if either Tanner graph has a 4-cycle or if the distance upper bound falls below the target.
\item Form $S_X,S_Z$ by the cyclic generation rule~\eqref{eq:cpm-row} and replace each $s$ by $C(s)$ to obtain $H_X,H_Z$. The CPM blocks ensure that $\tau_c$ in Definition~\ref{def:pp-ops} preserves both check sets. Since $s_{\rho(l)}=\mu s_l$ in every row, Theorem~\ref{thm:cpm} shows that the scaled cyclic shift $\gamma$ of Definition~\ref{def:pp-sym} also preserves both sets.
\item Check both girths. Retain codes meeting the girth bound in both sectors with $k=2mP-\operatorname{rank}H_X-\operatorname{rank}H_Z>0$.
\item In each sector, decompose the short-cycle seeds of the sizes considered in Step~2 into orbits under $\Gamma=\langle T,\gamma\rangle$. Use Algorithm~\ref{alg:distance} to search from each representative for a nontrivial logical operator of weight at most $W$. Reject the code if one is found. If both sectors exclude all such operators, accept the code with $d\ge D$.
\end{alglist}
For $J=3$ and $L>2J$, we have $d\le24$. Section~\ref{sub:affine-results} shows how to exceed this bound while retaining the column pairs and period.

\section{Constructing LP codes with a prescribed period at fixed check weights}\label{sec:en:4}
In the CPM--PP construction of Section~\ref{sec:en:3}, each half has as many block columns as the period. Specifying the row weight thus fixes the period. How can we choose a period for distance verification while keeping the checks light? In an LP code we keep the block columns fixed and cycle the qubits within all columns simultaneously. If the group $\Gamma$ generated by this shift is a subgroup of $\operatorname{Aut}(H_X,H_Z)$, one search suffices for all seeds in the same orbit. We set the row weights by the numbers of terms in the factor entries and specify the period by choosing the group used to form the factors.

Section~\ref{sub:weights} defines the LP codes and Section~\ref{sub:central} specifies the column permutation that partitions the seeds. Section~\ref{sub:lp-preserve} proves that it is an automorphism. Section~\ref{sub:lp-count} bounds the class sizes. We use these bounds to select a period and construct LP codes with a cyclic subgroup of the desired order in Sections~\ref{sub:lp-period} and~\ref{sub:lp-alg}.

\subsection{LP codes and check weights}\label{sub:weights}
To identify the permutations that preserve the checks, we express the blocks by left and right multiplication in a finite group $G$. This also explains orthogonality and how the term counts determine the check weights. We use the multiplication conventions of~\cite[Sec.~2, Eqs.~(1)--(4)]{lpext}.

\begin{definition}[LP codes from single-row factors]
We specialize the lifted product~\cite[Sec.~III-D]{lp}~\cite[Sec.~1.2, Definition~1]{pkgroup} to two single-row factors built from left and right multiplication in a finite group.\label{def:lp} Formally, let $r,s$ be the respective numbers of columns in the factors. For $g$ in a finite group $G$ of order $Q$, let $L_g,R_g$ be the permutation matrices of the maps $x\mapsto gx,\ x\mapsto xg$ in $\mathfrak S(G)$, with inputs indexing columns and outputs indexing rows. For $0\le i<r$ and $0\le j<s$, choose nonempty subsets $U_i,V_j\subseteq G$ and set, over the binary field,
\[
 A_i=\sum_{g\in U_i}L_g,\qquad B_j=\sum_{g\in V_j}R_g .
\]
Number the $rs+1$ block columns of each check matrix from $0$ to $rs$. Each contains $Q$ qubits indexed by $G$. The first $rs$ block columns correspond to pairs $(i,j)$ via the index $si+j$. Index the block rows of $H_X$ by $b=0,\ldots,s-1$ and those of $H_Z$ by $a=0,\ldots,r-1$. Stack the transposes of $B_b$ and $A_a$ in the last block column $rs$ of $H_X$ and $H_Z$, respectively. With the Kronecker delta $\delta$, the blocks are
\begin{equation}\label{eq:lp}
\begin{aligned}
 H_X[b,si+j]&=\delta_{bj}A_i, & H_X[b,rs]&=B_b^{\mathsf T},\\
 H_Z[a,si+j]&=\delta_{ai}B_j, & H_Z[a,rs]&=A_a^{\mathsf T}.
\end{aligned}
\end{equation}
Here the first index specifies the block row.\qed
\end{definition}
Arrange the first $rs$ block columns in an $r\times s$ rectangle indexed by $(i,j)$. X block row $b$ uses column $b$ of the rectangle and Z block row $a$ uses row $a$. They share the block column $sa+b$ at the intersection and the last block column outside the rectangle.

In block $(b,a)$ of $H_XH_Z^{\mathsf T}$ the intersection contributes $A_a B_b^{\mathsf T}$ and the last block column contributes $B_b^{\mathsf T} A_a$. These terms agree by $R_h^{\mathsf T}=R_{h^{-1}}$ and associativity, $g(xh)=(gx)h$. They cancel over the binary field, so the checks commute.

Write $\alpha_i=|U_i|,\ \beta_j=|V_j|$ for the term counts and $\alpha=\sum_i\alpha_i,\ \beta=\sum_j\beta_j$ for their totals. Distinct left multipliers send a common input to distinct outputs, as do distinct right multipliers. Thus every row and column of each component has as many ones as there are terms. The row weights in X block row $b$ and Z block row $a$ are
\begin{equation}\label{eq:lp-weights}
 w_X(b)=\alpha+\beta_b,\qquad w_Z(a)=\beta+\alpha_a.
\end{equation}
In block column $si+j$ the column weights are $\alpha_i$ and $\beta_j$ in the X and Z matrices, respectively. In the last block column they are $\beta$ and $\alpha$.

At fixed term counts, changing $Q$ leaves the row and column weights unchanged. The length is $(rs+1)Q$ and there are $(r+s)Q$ check rows in total, so the rate is at least $(r-1)(s-1)/(rs+1)$. The binary ranks of the two matrices give the exact rate.

\subsection{Cyclic shifts within block columns and equivalence of seeds}\label{sub:central}
We multiply the qubit indices in every block column on the right by the same group element. Seeds are equivalent if repeated multiplication maps one to the other. To commute with both left and right multiplication in~\eqref{eq:lp}, we use an element that commutes with every element of $G$. Such elements are central and form the center $Z(G)$.

\begin{definition}[Shift by a central element]\label{def:lp-sym}
A shift by a central element fixes each block column and multiplies all indices within it on the right by that element. Formally, for the LP code of Definition~\ref{def:lp}, the block columns and qubits have index sets
\[
 \Lambda=\{0,1,\ldots,rs\},
 \qquad \mathcal Q=\Lambda\times G,
\]
respectively. For $z\in Z(G)$ of order $m$, define the shift $\sigma_z\in\mathfrak S(\mathcal Q)$ by
\[
 \sigma_z(\lambda,x)=(\lambda,xz)\qquad(\lambda\in\Lambda,\ x\in G).
\]
The same $z$ acts in every column.\qed
\end{definition}
The shift $\sigma_z$ visits $x,xz,\ldots,xz^{m-1}$ in the same block column and first returns to $x$ after $m$ steps. Let $\Gamma=\langle\sigma_z\rangle$ be the cyclic group it generates. For a seed family closed under this group, the equivalence relation in Definition~\ref{def:seed} becomes
\begin{equation}\label{eq:lp-equivalence}
 A\sim_\Gamma B
 \quad\Longleftrightarrow\quad
 B=\sigma_z^t(A)\quad\text{for some integer }0\le t<m.
\end{equation}
All qubits of a seed must advance by the same number of steps $t$. If moving one seed to another requires different step counts for different qubits, the two seeds lie in different classes.

\subsection{A cyclic subgroup preserving both check sets}\label{sub:lp-preserve}
To omit one of two equivalent seeds, we must move the entire logical support along with the seed. We determine how the checks must move with the qubits. We state the LP symmetry of~\cite[Appendix~D.3, Eq.~(133)]{hong} and its use in distance verification~\cite[Appendix~B.2]{qed} for arbitrary factor widths $r,s$ in Definition~\ref{def:lp}.

\begin{theorem}[Preservation of checks under a shift by a central element]\label{thm:lp}
After a shift by a central element in every block column, reordering the checks within each block row restores both matrices. Formally, in Definition~\ref{def:lp} let $z\in Z(G)$ have order $m$. The shift $\sigma_z$ in Definition~\ref{def:lp-sym} satisfies the column symmetry condition~\eqref{eq:pp-symmetry}. Hence $\Gamma=\langle\sigma_z\rangle$ is a cyclic subgroup of $\operatorname{Aut}(H_X,H_Z)$ of order $m$. The corresponding row permutations take X check $(b,x)$ to $(b,xz)$ and Z check $(a,x)$ to $(a,xz)$.\qed
\end{theorem}
\noindent\textbf{Proof.}\quad Put $P=R_z$. For $g,x\in G$, associativity and centrality give
\[
 (gx)z=g(xz),\qquad (xg)z=x(gz)=x(zg)=(xz)g.
\]
Thus $P$ commutes with $L_g$ and $R_g$ and with their transposes $L_{g^{-1}}$ and $R_{g^{-1}}$. Commutation extends to sums, so every block $F$ in~\eqref{eq:lp}, including a zero block, satisfies $PF=FP$. Since $P^{\mathsf T}=P^{-1}$, we obtain $PFP^{\mathsf T}=F$.

Write $I_d$ for the identity matrix of order $d$. Acting by $P$ in the $rs+1$ block columns and in the $s$ X and $r$ Z block rows gives
\[
 P_{\sigma_z}=I_{rs+1}\otimes P,\quad
 R_X=I_s\otimes P,\quad R_Z=I_r\otimes P.
\]
Applying the block identity yields
\[
 R_XH_XP_{\sigma_z}^{\mathsf T}=H_X,\qquad
 R_ZH_ZP_{\sigma_z}^{\mathsf T}=H_Z.
\]
This proves~\eqref{eq:pp-symmetry}. Since $xz^t=x$ exactly when $m\mid t$, the shift $\sigma_z$ has order $m$.\qed

By Theorem~\ref{thm:lp}, the equivalence relation~\eqref{eq:lp-equivalence} saves searches. Shifting a nontrivial logical support containing $A$ by $t$ steps gives a nontrivial logical support of equal weight containing $B=\sigma_z^t(A)$. The inverse shift gives the converse, so existence up to weight $W$ is constant on each class. Searching from one representative per class suffices~\cite[Supplement, Lemma P5]{hz}.

\subsection{Class sizes and the number of representatives}\label{sub:lp-count}
To count how many seeds one representative covers, we ask when repeated applications of $\sigma_z$ first return the seed to itself as a set. This return time equals the class size. The qubits can exchange positions within the seed, so the set may return before a full cycle.

\begin{theorem}[Seed orbits under a shift by a central element]\label{thm:lp-orbits}
A seed whose size is coprime to the period first returns after a full cycle. Even when they share a divisor greater than one, we can bound the orbit size from below. Formally, let $z$ in Theorem~\ref{thm:lp} have order $m$. Its shift $\sigma_z$ generates a cyclic subgroup of the automorphism group satisfying \[\Gamma=\langle\sigma_z\rangle\leq\operatorname{Aut}(H_X,H_Z),\qquad |\Gamma|=m.\]For a seed $A$ of size $j$ there is a $b\mid\gcd(m,j)$ such that
\[
 |[A]_\Gamma|=\frac{m}{b}\ge\frac{m}{\gcd(m,j)}.
\]
In particular, $|[A]_\Gamma|=m$ if $\gcd(m,j)=1$.\qed
\end{theorem}
\noindent\textbf{Proof.}\quad The setwise stabilizer $\Gamma_A=\{\pi\in\Gamma\mid\pi(A)=A\}$ has order $b=|\Gamma_A|$. As a subgroup of the cyclic group of order $m$, it satisfies $b\mid m$.

The shift $\sigma_z^t$ maps $(\lambda,x)$ to $(\lambda,xz^t)$. Since $xz^t=x$ only when $m\mid t$, only the identity fixes any qubit. Each orbit of $\Gamma_A$ on the qubits in $A$ therefore has $b$ elements. These orbits partition $A$, so $b\mid j$. Thus $b\mid\gcd(m,j)$, and the orbit--stabilizer theorem~\cite[Theorem~3.16(c)]{conrad} gives
\[
 |[A]_\Gamma|=\frac{|\Gamma|}{|\Gamma_A|}=\frac{m}{b}
 \ge\frac{m}{\gcd(m,j)}.
\]
If $\gcd(m,j)=1$, then $b=1$.\qed

By Theorem~\ref{thm:lp-orbits}, one representative covers at least $m/\gcd(m,j)$ seeds. It covers exactly $m$ if $m$ and $j$ are coprime, as always holds for single-qubit seeds.

In either sector let $\mathcal A_j$ be a family of size-$j$ seeds closed under $\Gamma$. The permutations of Theorem~\ref{thm:lp} preserve Tanner cycle lengths, so the seeds from cycles of length $2j$ form such a family. Each class has size between $m/\gcd(m,j)$ and $m$, giving the orbit count bounds
\begin{equation}\label{eq:lp-seed-count}
 \frac{|\mathcal A_j|}{m}\le |\mathcal A_j/\Gamma|
 \le \frac{\gcd(m,j)}{m}|\mathcal A_j|.
\end{equation}
If $\mathcal A_j$ is nonempty, the fraction of representatives is at most $\gcd(m,j)/m$. The denominator of this fraction counts translation orbits $N_j$ for CPM--PP codes and all seeds $|\mathcal A_j|$ for LP codes. Theorems~\ref{thm:orbits} and~\ref{thm:lp-orbits} give the same lower bound $m/\gcd(m,j)$ on the number covered by one representative. We compare this bound for each required $j$ and choose $m$ to make it large subject to the length and check weight constraints. A larger lower bound gives a smaller upper bound $\gcd(m,j)/m$ on the fraction.

\subsection{Constructing LP codes with a cyclic subgroup of prescribed order}\label{sub:lp-period}
Suppose we have chosen $m$ using~\eqref{eq:lp-seed-count}. By Theorem~\ref{thm:lp}, a central element of order $m$ guarantees the required subgroup for any choice of elements in the factors. We obtain one by taking the direct product of a finite group $K$ and a cyclic group of order $m$.

For a prescribed period $m\ge2$, take
\begin{equation}\label{eq:group}
 G=K\times\mathbb Z/m\mathbb Z,\qquad
 (x,a)(y,b)=(xy,a+b).
\end{equation}
Specify each term by an element of $K$ and a shift. When the projections onto $K$ are distinct within each component, this is the direct product case of the group extension lift in~\cite[Eqs.~(8)--(10) and Proposition~1]{hl}. Let $S$ be the permutation matrix for $c\mapsto c+1$. Then
\[
 L_{(x,a)}=L_x^{(K)}\otimes S^a,\qquad
 R_{(y,b)}=R_y^{(K)}\otimes S^b .
\]
The superscript $(K)$ denotes multiplication in $K$. Advancing the cyclic input index by one advances the output index by one in every term. Transposition inverts the permutation and reverses the sign of the shift. With $1_K$ the identity of $K$, the element $z=(1_K,1)$ is central of order $m$. The shift $\sigma_z$ advances only the cyclic index in each block column.

A qubit is specified by its block column $\lambda$, an element $x$ of $K$ and a cyclic index $c$. Applying $\sigma_z$ repeatedly gives the column generation rule
\begin{equation}\label{eq:lp-generate}
 \sigma_z^t(\lambda,(x,0))=(\lambda,(x,t)),\qquad 0\le t<m.
\end{equation}
By Theorem~\ref{thm:lp}, changing the cyclic index of a qubit from zero to $t$ adds $t$ to the cyclic index of each adjacent check. Within each block column, the neighbors at index zero for each $x\in K$ therefore determine every column.

By~\eqref{eq:lp-equivalence}, two single-qubit seeds are equivalent exactly when they have the same $\lambda$ and $x$. Only $c$ varies within a class. Choosing one qubit per $x\in K$ in each block column gives a complete set of representatives.

Let $S_3$ denote the symmetric group on three letters. The Mitten codes of lengths 150 and 300 use $(\mathbb Z/5\mathbb Z)\times S_3$ and $(\mathbb Z/10\mathbb Z)\times S_3$, respectively~\cite[Table~1]{mitten}. The distance verification in~\cite[Table~7 and Appendix~B.2]{qed} exploits the cyclic factors of orders 5 and 10.

\begin{example}[LP check matrices with fixed row weights]
Let\label{ex:lp-array} $r=s=2$ and write $\boldsymbol A=[A_0\ A_1]$ and $\boldsymbol B=[B_0\ B_1]$. Block columns $0,1,2,3$ in~\eqref{eq:lp} correspond to $(0,0),(0,1),(1,0),(1,1)$, respectively. The last block column, numbered $4$, is $\boldsymbol B^{\mathsf T}$ in $H_X$ and $\boldsymbol A^{\mathsf T}$ in $H_Z$.
\[
 H_X=\left[\begin{array}{@{}cccc|c@{}}
 A_0&0&A_1&0&B_0^{\mathsf T}\\
 0&A_0&0&A_1&B_1^{\mathsf T}
 \end{array}\right],\qquad
 H_Z=\left[\begin{array}{@{}cccc|c@{}}
 B_0&B_1&0&0&A_0^{\mathsf T}\\
 0&0&B_0&B_1&A_1^{\mathsf T}
 \end{array}\right].
\]
In Mitten codes~\cite[Definition~4, Eqs.~(1) and~(2)]{mitten} and the LP codes in~\cite[Sec.~3, Table~1]{lpext}, each of the four components has three terms, giving uniform row weight 9. Here $B_0$ has four terms and the other components have three each. By~\eqref{eq:lp-weights} the upper and lower block rows of $H_X$ have weights 10 and 9, respectively, and both block rows of $H_Z$ have weight 10.

Take $K=\mathbb F_7\rtimes\mathbb Z/6\mathbb Z$ of order 42 in~\eqref{eq:group}, with multiplication $(u,b)(v,c)=(u+3^b v,b+c)$~\cite[Sec.~3, Eq.~(7)]{lpext}. Each block column contains $42m$ qubits, so we can vary the length $n=210m$ through $m$ at fixed check weights.\qed
\end{example}

\begin{example}[Choosing the period and the factor matrices]\label{ex:lp-count}
For Example~\ref{ex:lp-array}, set the target distance to $D=36$ and require girth at least 6. The minimum column weight is $J=3$ in both sectors. At $W=35$ the Moore bound~\eqref{eq:moore} gives $M(3,8)=30\le35<M(3,9)=46$. By~\eqref{eq:cycle-cutoff} in Corollary~\ref{thm:seed}, $\ell_{35}=8$ and the seed sizes in~\eqref{eq:seed-range} satisfy $3\le j\le8$.

For a short-cycle search we chose $m=11$, the smallest integer at least two coprime to every such $j$. The bounds in~\eqref{eq:lp-seed-count} coincide, so each representative covers 11 seeds of its own size. Each block column has length $42\cdot11=462$, giving a code of length $210\cdot11=2{,}310$.

By Theorem~\ref{thm:lp}, varying the group elements in the factors $\boldsymbol A,\boldsymbol B$ preserves the cyclic symmetry. We \href{https://github.com/kasaikenta/ogawa-kasai-short-cycle-data/blob/70de57a19002c7bbb875a8bf873ef626744f7ceb/codes/LP2310/README.md\#how-the-factor-matrices-were-selected}{sampled and paired the factors}~\cite{appendixdata} to obtain 125 pairs with girth at least six in both sectors.

As in the definition of Mitten codes~\cite[Definition~4]{mitten}, we also required both $A_1$ and $B_1$ to be invertible over the binary field. In Example~\ref{ex:lp-array}, block columns $2,3$ of $H_X$ form a block diagonal submatrix with two copies of $A_1$. Block columns $1,3$ of $H_Z$ do the same with $B_1$. Both matrices thus have full row rank.

Checking the factor kernels as in Section~\ref{sub:split} eliminated 77 pairs with a nontrivial logical operator of weight at most 35. From the remaining 48 pairs we chose one with a nontrivial Z logical operator of weight 36. This gives only the upper bound $d\le36$. Section~\ref{sub:lp-results} establishes the lower bound.

Both selected factor matrices~\cite{appendixdata} have size $462\times924$. Writing $I$ for the identity matrix of order 462, we have
\[
\begin{aligned}
 \boldsymbol A&=\Bigl[\,\underbrace{I+L_{((4,1),7)}+L_{((5,0),2)}}_{A_0}
 \qquad\underbrace{I+L_{((6,3),6)}+L_{((4,3),10)}}_{A_1}\,\Bigr],\\
 \boldsymbol B&=\Bigl[\,\underbrace{I+R_{((0,5),2)}+R_{((6,5),8)}+R_{((0,2),0)}}_{B_0}
 \qquad\underbrace{I+R_{((0,2),7)}+R_{((0,3),8)}}_{B_1}\,\Bigr].
\end{aligned}
\]
For instance, the second term of $A_0$ sends $c$ to $c+7$ and its transpose sends $c$ to $c-7$. In either case advancing the input by one advances the output by one.

For the resulting code, the shift groups the seeds from six-cycles into 646 classes from 7,106 X seeds and 464 classes from 5,104 Z seeds~\cite{appendixdata}. To certify the distance, we instead searched from the last block column for supports meeting it and checked the factor kernels for all other supports~\cite[Sec.~3.6]{qed}. In the first case, single qubits in the last column suffice as seeds. Fix $x\in K$ and write $q_c=(4,(x,c))$. The column generation rule~\eqref{eq:lp-generate} gives $\sigma_z(q_c)=q_{c+1}$ modulo 11. Hence~\eqref{eq:lp-equivalence} gives
\[
 [\{q_0\}]_\Gamma=\bigl\{\{q_0\},\{q_1\},\ldots,\{q_{10}\}\bigr\}.
\]
By Theorem~\ref{thm:lp-orbits} with $j=1$, one representative per $x$ suffices for any period $m$. The $462/11=42$ representatives searched in each sector~\cite{appendixdata} therefore reflect the size of $K$. We chose period 11 so that even the short-cycle seeds would all have full orbits.\qed
\end{example}

\subsection{Choosing the period and constructing LP codes for distance verification}\label{sub:lp-alg}
The choice of period affects both the fraction of representatives and the length. With $r,s,K$ and the term counts fixed in~\eqref{eq:group}, the row weights stay fixed while $n=(rs+1)|K|m$ grows linearly with $m$. Among the $|K|m$ single-qubit seeds in the last block column, the fraction of representatives $1/m$ decreases with $m$ but their number stays at $|K|$. The fraction alone does not determine search time.

\noindent\paperlabel{alg:lp}{2}Algorithm~2 takes a target distance $D\ge2$, lower bounds on girth ($2h\ge6$) and rate, and upper bounds on row weight and length. We choose the term counts from the check weight constraint and the subgroup order from the seed sizes and length constraint, then construct matrices meeting both requirements.
\begin{alglist}
\item Choose the factor widths $r,s$ and term counts $\alpha_i,\beta_j$ so that both row weights in~\eqref{eq:lp-weights} meet the upper bound. Require the minimum column weight to satisfy $J=\min_{i,j}\{\alpha_i,\beta_j\}\ge2$.
\item Set $W=D-1$. When choosing a period from short cycles, apply Corollary~\ref{thm:seed} with $J,h,W$ to obtain the range~\eqref{eq:seed-range}.
\item Consider finite groups $K$ and periods $m\ge2$ such that $(rs+1)|K|m$ meets the length bound and each term count is at most $|K|m$. For each $j$ from Step~2, compare the upper bounds $\gcd(m,j)/m$ on the fraction of representatives from~\eqref{eq:lp-seed-count} to choose $m$. Skip this comparison if the range is empty. For single-qubit seeds use the fraction $1/m$ and the count $|K|$ in the last block column.
\item Form the direct product~\eqref{eq:group}. Choose the prescribed number of distinct group elements for each $U_i,V_j$. In each block column and for each $x\in K$, compute the column at cyclic index zero using~\eqref{eq:lp}.
\item Generate the remaining columns by advancing the cyclic indices of each qubit and its adjacent checks together $m-1$ times as in~\eqref{eq:lp-generate}. By Theorem~\ref{thm:lp}, the shift $\sigma_z$ for $z=(1_K,1)$ preserves both check sets.
\item Compute the girths and ranks in both sectors. Keep candidates meeting both girth bounds with $k=n-\operatorname{rank}H_X-\operatorname{rank}H_Z>0$ and rate $k/n$ at least the required rate.
\item Use Algorithm~\ref{alg:distance} to search for nontrivial logical operators of weight at most $W$. For short-cycle seeds take one representative per class in~\eqref{eq:lp-equivalence}. For the split in Section~\ref{sub:split}, search from representatives in the last block column for supports meeting it and check the factor kernels for disjoint supports. Reject the code if any such operator is found. Accept it with $d\ge D$ if both sectors exclude all such operators.
\end{alglist}

\section{Certifying the distance of a candidate code}\label{sec:en:5}
The symmetries chosen in Sections~\ref{sec:en:3} and~\ref{sec:en:4} determine which seeds can represent the others. To decide whether to accept a candidate, we search from representatives for nontrivial logical operators of weight below the target distance. We first give the procedure for updating the distance bounds, then justify pruning in the short-cycle search and explain how to split the search for LP codes.

\subsection{Searching from representatives and updating the bounds}\label{sub:bounds}
To verify the distance, we use the search condition~\eqref{eq:seed-target} in Definition~\ref{def:seed} and its Z counterpart to decide whether a nontrivial logical operator of weight at most $W$ exists. A short-cycle search takes the qubit set of a cycle as the seed $A$. For LP codes we can also split the search according to whether the support meets the last block column~\cite[Sec.~3.6]{qed}~\cite[Sec.~3]{lpext}.

\noindent\paperlabel{alg:distance}{3}Algorithm 3 assumes $k>0$. Set $(H,F)=(H_Z,H_X)$ for X and $(H,F)=(H_X,H_Z)$ for Z. A binary row vector $v$ satisfying $Hv^{\mathsf T}=0$ and $v\notin\operatorname{row}F$ represents a nontrivial logical operator. If this operator has weight $w$, then $d\le w$. If a verified permutation exchanges the two check sets, then $d_X=d_Z$ and it suffices to search the X sector~\cite[Supplement, Lemma P6]{hz}.
\begin{alglist}
\item Assume neither check matrix has a zero column. Every single qubit then has nonzero syndrome, giving an initial lower bound of two. Set the initial upper bound to the weight of a known nontrivial logical operator. If none is known, extend a basis of $\operatorname{row}H_X$ to a basis of $\ker H_Z$ and use the weight of any added vector.
\item For a threshold test, return $d\ge D$ if the lower bound is at least $D$ and $d<D$ if the upper bound is below $D$. If the bounds agree, return the distance. Otherwise choose an integer $W$ at least the lower bound and below the upper bound. To test a target $D$, take $W=D-1$ whenever it lies in this range. In a sector where $\operatorname{row}H$ contains the all-ones vector, all kernel vectors have even weight~\cite[Appendix~A]{qed}. Set the sector cutoff to $W_H=2\lfloor W/2\rfloor$ in this case and to $W_H=W$ otherwise.

For a short-cycle search, check the column weight and girth assumptions and substitute the sector cutoff $W_H$ for $W$ in Corollary~\ref{thm:seed}. If the range of seed sizes~\eqref{eq:seed-range} is empty, skip the search in that sector. Otherwise, enumerate the seeds of type $C_j$ for each $j$ in the range and retain one representative per orbit as in Definition~\ref{def:seed}~\cite[Supplement, Lemma P5]{hz}. For PP codes with both within-column translation symmetry (Definition~\ref{def:pp-ops}) and scaled cyclic shift symmetry (Definition~\ref{def:pp-sym}), first partition $\mathcal A_j$ into $N_j$ translation orbits $[A]_T$. Then apply the scaled cyclic shift via $[A]_T\mapsto[\gamma A]_T$ to partition $\mathcal A_j/T$ into $R_j$ orbits. From each of these orbits, select one translation orbit and use its representative as a seed.

Alternatively, for a PP code take $j=1$ and start from one qubit per orbit~\cite[Sec.~V-A, Algorithm~2]{pp}~\cite[Appendix~B.1]{lee}. In this case the orbit reduction applies to all qubits, without any condition on cycle lengths.

For LP codes, Theorem~\ref{thm:lp} allows us to use the group generated by the shift $\sigma_z$. For supports meeting the last block column, search from one single-qubit seed per orbit in that column. For disjoint supports examine the factor kernels as in Section~\ref{sub:split}.
\item In the original code, skip any representative seed $A$ with $|A|>W_H$. For each remaining seed, initialize the partial support $U$ to $A$. At every node, including $|U|=W_H$, first compute $H\mathbf{1}_U^{\mathsf T}$. If it vanishes, use Gaussian elimination over the binary field to test whether $\mathbf{1}_U\notin\operatorname{row}F$. Only if this test passes do we accept $S=U$ as the support of a nontrivial logical operator and record its indicator vector $\mathbf{1}_S$. Stop the branch if the syndrome is zero or $|U|=W_H$. Otherwise choose an unsatisfied check and branch to $U\cup\{q\}$ for each neighboring qubit $q\notin U$~\cite[Sec.~V]{cluster}~\cite[Algorithm~2]{pp}~\cite[Appendix~B]{lee}.
\item If we find a nontrivial logical operator, lower the upper bound to its weight $|S|$. If all required searches rule out nontrivial logical operators of weight at most $W$, raise the lower bound to $W+1$, rounding up to an even integer if both sectors have even weight. Return to Step~2. On interruption report the verified interval. If the lower bound is below $D$ and the upper bound is at least $D$ when the search stops, the decision remains open.
\end{alglist}

\subsection{Pruning without missing a minimum support}\label{sub:pruning}
It suffices to preserve one path to the support of a minimum-weight nontrivial logical operator. We show why such a path starts at a representative and then use cycle lengths and the positions of unsatisfied checks to identify branches that can be discarded.

Suppose a given sector contains a nontrivial logical operator of weight at most $W_H$. Let $S$ be the support of such an operator of minimum weight. If a nonempty proper subset had zero syndrome, so would its complement in $S$. If both were stabilizers, their sum would be a stabilizer. Thus one would be a lighter nontrivial logical operator, contradicting minimality. This justifies stopping a branch at zero syndrome in Step~3~\cite[Supplement, Lemma P2]{hz}. Now map a seed $A\subseteq S$ to its representative $\pi(A)$. By Definition~\ref{def:seed}, $\pi(S)$ is also the support of a nontrivial logical operator of the same weight. Whenever the partial support $U$ satisfies $\pi(A)\subseteq U\subsetneq\pi(S)$, each unsatisfied check touches a qubit in $\pi(S)\setminus U$. Adding one such qubit at each step reaches $\pi(S)$.

In the short-cycle search we can start from a shortest cycle in $S$. We may therefore discard any branch containing a shorter cycle~\cite[Supplement, Lemma P16]{hz}. If $U$ covers more than half the support of a row of $F$, adding that row to any logical operator supported on a superset of $U$ reduces its weight without changing its logical action. We can therefore discard this branch~\cite[Supplement, Lemma P3]{hz}. We also prune branches whose remaining weight cannot cover the unsatisfied checks~\cite[Supplement, Lemmas P9 and P11]{hz}.

For uniform column weight three and girth at least six, paths of length four between unsatisfied checks sharpen the pair test~\cite[Supplement, Lemma P11]{hz}. Missing paths force additional qubits to repair checks that would otherwise become unsatisfied. We prune when the resulting lower bound on the number of additional qubits exceeds the remaining weight. The \href{https://github.com/kasaikenta/ogawa-kasai-short-cycle-data/blob/70de57a19002c7bbb875a8bf873ef626744f7ceb/checks/search/README.md\#checking-the-pruning-rules}{criterion and proof} are given in~\cite{appendixdata}.

\subsection{Splitting the search at the last block column}\label{sub:split}
The role of symmetry depends on whether the support meets the last block column of~\eqref{eq:lp}. In the first case we partition the single-qubit seeds in that column into $\langle\sigma_z\rangle$-orbits. In the disjoint case we separate the check equations by factor.

For supports meeting the last block column, take one single-qubit seed per orbit in that column~\cite[Secs.~2.2 and~3.6]{qed}. This suffices because a qubit of the support in that column can be shifted to its representative. With no shortest cycle fixed, pruning by cycle length does not apply.

Consider a Z operator with zero X syndrome and support disjoint from the last block column. Let $x_{ij}$ be the indicator vector of its support in block column $si+j$. The equations separate as $\sum_i A_i x_{ij}=0$ for each $j$. The components for different $j$ each have zero syndrome and have disjoint supports. If their sum is nontrivial, at least one component is nontrivial and weighs no more than the sum. We can thus search the kernel of $[A_0\ \cdots\ A_{r-1}]$ from single qubits and test membership in $\operatorname{row}H_Z$ for each embedding of a kernel vector at a fixed $j$.

For X we solve $\sum_j B_j x_{ij}=0$ for each $i$ and search the kernel of $[B_0\ \cdots\ B_{s-1}]$. We accept an embedded vector as a nontrivial X logical operator only if it lies outside $\operatorname{row}H_X$.

In each sector, excluding nonzero vectors through weight $W_H$ in the corresponding factor kernel rules out nontrivial logical operators disjoint from the last block column up to that weight. The two cases together find a nontrivial logical operator within the cutoff if one exists. This justifies Step~4.
\section{Certified distances of the new codes and comparison with earlier results}\label{sec:en:6}
We first compare the minimum distances of two codes with identical length, dimension, column weight and row weight. We then compare distance guarantees across codes that differ in these parameters, taking rate and check weights into account (Table~\ref{tab:codes}). Table~\ref{tab:seeds} shows how the symmetries chosen at the design stage group the seeds. Sections~\ref{sub:cpm-results} through~\ref{sub:lp-results} give the lower bounds from exhaustive searches and the upper bounds from nontrivial logical operators for the CPM--PP, APM--PP and LP codes.
\begin{table}[!htbp]\centering
\caption{Earlier codes and our constructions. The first two rows compare minimum distances at fixed length, dimension, column weight and row weight. The third entry of $[\![n,k,d]\!]$ gives the exact distance or its bounds. We list all column and row weights in the two check matrices. Each entry marked “This work” links to the verification records~\cite{appendixdata,apmdata}.}
\label{tab:codes}
\small\setlength{\tabcolsep}{4pt}\renewcommand{\arraystretch}{1.08}
\begin{tabular}{@{}lllrccc@{}}\toprule
Family & Source & Parameters & Rate & Col.\ wt. & Row wt. & Girth\\
\midrule
CPM--PP & \cite{lee} & $\tricode{3684}{1234}{24}$ & 33.50\% & $4$ & $12$ & 6\\
CPM--PP & \href{https://github.com/kasaikenta/ogawa-kasai-short-cycle-data/tree/70de57a19002c7bbb875a8bf873ef626744f7ceb/codes/CPM3684}{This work} & $\tricode{3684}{1234}{36}$ & 33.50\% & $4$ & $12$ & 8\\
\addlinespace[2pt]
CPM--PP & \cite{explicit,hz} & $\tricode{1270}{260}{34\le d\le48}$ & 20.47\% & $4$ & $10$ & 6\\
CPM--PP & \href{https://github.com/kasaikenta/ogawa-kasai-short-cycle-data/tree/70de57a19002c7bbb875a8bf873ef626744f7ceb/codes/P281_Coset14}{This work} & $\tricode{3934}{1692}{36\le d\le84}$ & 43.01\% & $4$ & $14$ & 8\\
\midrule
APM--PP & \cite[Table~1]{explicit} & $\tricode{3072}{772}{32}$ & 25.13\% & $3$ & $8$ & 8\\
APM--PP & \href{https://github.com/kasaikenta/ogawa-kasai-short-cycle-data/tree/70de57a19002c7bbb875a8bf873ef626744f7ceb/codes/APM2920}{This work} & $\tricode{2920}{734}{36\le d\le40}$ & 25.14\% & $3$ & $8$ & 8\\
APM--PP & \href{https://github.com/kasaikenta/sc-lp-distance-data/blob/dcecb53f72549654267c05445a13d5b0c408e178/EVIDENCE.md\#apm-cutoff-38-and-the-tsubame-hit}{This work} & $\tricode{3880}{974}{40}$ & 25.10\% & $3$ & $8$ & 8\\
\midrule
LP & \cite[Table~1]{lpext} & $\tricode{1650}{330}{30}$ & 20.00\% & $3,6$ & $9$ & 4\\
LP & \cite[Table~1]{lpext} & $\tricode{2500}{500}{30}$ & 20.00\% & $3,6$ & $9$ & 4\\
LP & \href{https://github.com/kasaikenta/ogawa-kasai-short-cycle-data/tree/70de57a19002c7bbb875a8bf873ef626744f7ceb/codes/LP2310}{This work} & $\tricode{2310}{462}{36}$ & 20.00\% & $3,4,6,7$ & $9,10$ & 6\\
\bottomrule\end{tabular}
\end{table}

Both codes in the first two rows of Table~\ref{tab:codes} encode 1,234 logical qubits in 3,684 physical qubits. In each of the X and Z check matrices, each qubit participates in four checks and each check acts on twelve qubits. Under these constraints, our code has minimum distance 36, twelve more than the reported value of 24~\cite[Fig.~6(b) and Appendix~E.2]{lee}. The girth increases from 6 to 8. We verified the earlier girth using the \href{https://github.com/ultra-high-rate-qec/design-principles-data/blob/306b31d113bd4b64e42181d613ebe0d1c2199d6d/decoding/code_capacity/inputs/cpm/qc_3684_1234.cpm}{published shift array}. The \href{https://github.com/ultra-high-rate-qec/design-principles-data/blob/306b31d113bd4b64e42181d613ebe0d1c2199d6d/decoding/code_capacity/inputs/catalog.csv}{input catalogue} records a lower bound of 18. We use the distance of 24 reported in the paper.

For the length-1,270 CPM--PP code we combine the original lower bound of 34~\cite[Table~1 and Sec.~3]{explicit} with the subsequently reported upper bound of 48~\cite[Table~I, code7]{hz}. We checked that the two reports use identical check matrices and verified the nontrivial Z logical operator of weight 48. This interval does not determine how the distance compares with 36.

At column weight 3 and row weight 8, the length-2,920 APM--PP code uses 152 fewer qubits than the earlier length-3,072 code and has certified distance at least 36. The length-3,880 code uses 808 more qubits than the same earlier code and increases the distance by eight. The two new codes could have the same distance since the upper bound for the shorter one is also 40. At rate $1/5$, our LP code uses 190 fewer qubits than the length-2,500 code and raises the distance from 30 to 36. Its maximum row weight increases from 9 to 10, and it is longer than the length-1,650 example.

For all five lower bounds in Table~\ref{tab:codes}, we compared the lists of search partitions with the completion records~\cite{appendixdata,apmdata} and found no omissions or duplicates. For the LP code we independently regenerated the branch prefixes defining the partitions. For the PP codes in~\cite{appendixdata} we reran a sample of the partitions. For the length-3,880 code we used the completed search records in~\cite{apmdata}. We did not independently repeat any of the full searches.

\begin{table}[!htbp]\centering
\caption{Starting points for distance certification~\cite{appendixdata,apmdata}. Before cycling, we count translation orbits of size-$j$ seeds for PP and single qubits in the last block column for LP. After cycling with period $m$, we count representatives. The ratio is the first count divided by the second.}
\label{tab:seeds}
\small\setlength{\tabcolsep}{5pt}\renewcommand{\arraystretch}{1.08}
\begin{tabular}{@{}lrcccrrr@{}}\toprule
Family & Length & Sector & $m$ & $j$ & Before & After & Ratio\\
\midrule
CPM--PP & 3,684 & X & 6 & 4--6 & 371,037 & 62,412 & 5.94\\
CPM--PP & 3,934 & X & 7 & 4--6 & 1,086,967 & 155,281 & 7.00\\
\midrule
APM--PP & 2,920 & X & 4 & 4--8 & 1,379,223 & 345,596 & 3.99\\
APM--PP & 2,920 & Z & 4 & 4--8 & 1,380,477 & 345,920 & 3.99\\
APM--PP & 3,880 & X, Z each & 4 & 1 & 40 & 10 & 4.00\\
\midrule
LP & 2,310 & X, Z each & 11 & 1 & 462 & 42 & 11.00\\
\bottomrule\end{tabular}
\end{table}
In Table~\ref{tab:seeds} we searched only the X sector for CPM--PP and both sectors separately for APM--PP. The LP row covers only supports meeting the last block column and excludes the factor-kernel searches. The number of branches varies across representatives, so the ratios do not determine the reduction in running time.

\subsection{Certified distances of the CPM--PP codes}\label{sub:cpm-results}
Our two CPM--PP codes use the same seed sizes but different periods for distance verification. In the notation of Section~\ref{sub:period}, the counts before and after cycling in Table~\ref{tab:seeds} are $\sum_j N_j$ and $\sum_j R_j$.

In both codes the rows of any block row of either check matrix sum to the all-ones vector. Thus only even weights occur, and a search through weight 34 suffices to prove $d\ge36$. Column weight 4 and girth 8 give cycles of lengths 8, 10 and 12 by Example~\ref{ex:cycle-lengths}. Under the hypotheses of Section~\ref{sub:pp-candidates}, row weight 10 implies $d\le10$, so we consider row weights 12 and 14.

For our length-3,684 code, we set $m=6$ to retain row weight 12 and divided the twelve block columns into two groups of six. The cyclic shift advances both groups by one position simultaneously. We used Algorithm~\ref{alg:build} with $p=307$ and $\mu=18$. We chose the column pairs with distinct column-pair offsets in each row and column of $(\delta_{ii'})$ and solved the slope condition~\eqref{eq:slope}.

Both matrices have rank 1,225, giving $k=3684-2\cdot1225=1234$. We verified that the published permutation~\cite{appendixdata} exchanges the X and Z checks, so it suffices to search from the X representatives in Example~\ref{ex:orbit-count}.

An independent enumeration confirmed the representative sets. Algorithm~\ref{alg:distance} excluded nontrivial logical operators through weight 34. For the upper bound alone we restricted the search to supports invariant under $\gamma^2$, the square of the scaled cyclic shift $\gamma$, and found a nontrivial X logical operator of weight 36. Its Z syndrome vanishes and appending the indicator vector of its support to $H_X$ raises the rank to 1,226. Hence $d=36$.

For the length-3,934 code we take $m=7$, $p=281$ and $\mu=59$. Example~\ref{ex:orbit-count} gives $R_j=N_j/7$. The fraction of representatives is smaller than for $m=6$, but the larger initial number of orbits leads to more representatives overall (Table~\ref{tab:seeds}). We excluded nontrivial X logical operators through weight 34 and verified a permutation exchanging the X and Z checks. Nontrivial X and Z logical operators of weight 84~\cite{appendixdata} give $36\le d\le84$. The weight-36 search remains incomplete.

\subsection{Construction and distance bounds for an APM--PP code}\label{sub:affine-results}
Can an affine extension exceed the CPM--PP distance bound at fixed row and column weights? We preserve the column pairs and period and compare the distance lower bound after extension with the original upper bound.

Besides the earlier APM--PP code in Table~\ref{tab:codes}, a CPM lift of a base built from affine cosets gives a $\tricode{16384}{4142}{32}$ code~\cite[Proposition~4.1]{coset} with the same column weight 3 and row weight 8. For CPM--PP codes of column weight 3 and row weight 8, Section~\ref{sec:en:3} gives $d\le24$.

\begin{example}[Affine extension achieving distance at least 36 at row weight 8]\label{ex:affine}
The length-584 code in Example~\ref{ex:cpm-array} has $p=73$, $\mu=27$, $m=4$ and minimum distance 16~\cite{appendixdata}. We retain the shifts and column pairs and add affine permutations modulo 5 on the second coordinate. Example~\ref{ex:pp-array} in Appendix~\ref{app:apm} gives the arrays preserving orthogonality and the period-four symmetry. The block size becomes $73\cdot5=365$, giving $n=8\cdot365=2920$ and $k=734$. The rate is 25.14\% at unchanged row weight 8 and column weight 3.

Each check matrix has column weight 3, so its rows sum to the all-ones vector. Both X and Z logical operators therefore have even weight. We grouped seeds of sizes 4 through 8 first by translations of the first coordinate and then by the period-four shift (Table~\ref{tab:seeds}). We excluded nontrivial logical operators through weight 34 in both sectors, giving $d\ge36$. A nontrivial logical operator of weight 40~\cite{appendixdata} gives $36\le d\le40$. The lower bound alone exceeds the upper bound of 24 for the original CPM construction. The \href{https://github.com/kasaikenta/ogawa-kasai-short-cycle-data/tree/70de57a19002c7bbb875a8bf873ef626744f7ceb/checks/search}{search counts before and after extension and the pruning criteria} are available in the dataset~\cite{appendixdata}.\qed
\end{example}

\subsection{Designing an APM--PP code from qubit orbits}\label{sub:apm-design}
How few seeds suffice if we start from a single qubit? Translations of the first coordinate relate precisely the qubits in the same block column with the same second coordinate. With $q$ values of that coordinate in each of $2m$ columns, translations leave $2mq$ seeds. If the shift cycles the $m$ columns in each half while preserving the second coordinate, only the half and the second coordinate distinguish the orbits. This is the case $j=1$ of Theorem~\ref{thm:orbits}. We need just $2q$ seeds in each sector.

As in Example~\ref{ex:affine}, take $J=3$, $m=4$ and $q=5$. We change the first modulus from 73 to 97 while keeping the number of seeds at ten per sector. Since $22^2=-1$ modulo 97, the multiplier $\mu=22$ has order four. In each row we specify the initial column of each half and generate both halves by the same recurrence. We can then vary the coefficients that affect the distance without changing the number of seeds.

As in Section~\ref{sub:pairs}, index the left and right columns by $l=t$ and $l=4+t$, respectively, for $0\le t<4$. The verification records~\cite{apmdata} interleave the two halves. Let $\lambda$ denote the column index in that order. Both conventions use the same index $x$ within a column. The correspondence is
\begin{equation}\label{eq:apm-order}
 l=t+4e,\qquad \lambda=2t+e,\qquad
 e=0\ \text{(left)},\quad e=1\ \text{(right)}.
\end{equation}
Thus the initial columns $l=0,4$ correspond to $\lambda=0,1$, and advancing one column in both halves adds two to $\lambda$ modulo eight.

Order the rows as $X_0,X_1,X_2,Z_0,Z_1,Z_2$. For now we suppress the row index. Write $(u,v)=(x\bmod97,x\bmod5)$. In the notation of~\eqref{eq:apm-triple}, a block $[s;c,d]$ maps $(u,v)$ to $(u+s,cv+d)$. The first column on the left fixes $v$ and the first on the right applies $h(v)=av+b$. To advance one column in either half, multiply the shift by 22 and apply $g(v)=\alpha v+\beta$ to the second output coordinate. With initial shifts $\xi,\zeta$ we obtain
\begin{equation}\label{eq:apm-step}
 f_0=[\xi;1,0],\qquad f_4=[\zeta;a,b],\qquad
 [s;c,d]\longmapsto[22s;\alpha c,\alpha d+\beta].
\end{equation}
We compute the first coordinate modulo 97 and the second modulo 5. Following Theorem~\ref{thm:branch} in Appendix~\ref{app:apm}, we use the same column pairs in both coordinates. For X row $i$ and Z row $i'$, pair right column $4+t$ with left column $(t+\delta_{ii'})\bmod4$. We retain the offsets of Example~\ref{ex:cpm-array},
\begin{equation}\label{eq:apm-delta}
 (\delta_{ii'})=\begin{pmatrix}1&3&0\\3&0&1\\0&1&3\end{pmatrix}.
\end{equation}

\noindent\paperlabel{alg:apm}{4}Algorithm 4 constructs $H_X,H_Z$ from a parameter $\theta\in\mathbb F_{97}$ for the initial shifts, a generator $r\in\{2,3\}$ of $\mathbb F_5^\times$ and a vector $\boldsymbol y\in\mathbb F_5^4$ for the constant terms in the second coordinate. Write $\delta=\delta_{ii'}$ for each row pair.
\begin{alglist}
\item Match the first-coordinate shift differences in paired columns. Solve the initial shift equations modulo 97,
\begin{equation}\label{eq:apm-phase}
 \zeta_{Z_{i'}}-\zeta_{X_i}=22^\delta(\xi_{Z_{i'}}-\xi_{X_i}),\qquad
 \xi_{X_0}=\zeta_{X_0}=0.
\end{equation}
This form of the slope condition~\eqref{eq:slope} avoids division and preserves the pairing even when both sides vanish. The coefficient matrix has rank 10 in 12 unknowns. Adding $\zeta_{Z_1}=22\theta$ and $\zeta_{Z_2}=22$ raises the rank to 12. This sets the two rightmost shifts $(s^Z_{1,7},s^Z_{2,7})$ to $(\theta,1)$ and omits the case $s^Z_{2,7}=0$.
\item Express the multipliers of $g,h$ in Example~\ref{ex:pp-array} as powers of 2. Replace the base by $r$ and retain the exponents. In the row order above this gives
\begin{equation}\label{eq:apm-powers}
 (\alpha)=(r^3,r^3,r^2,r^2,r,r),\qquad
 (a)=(1,r^2,r^3,r^3,r^2,1).
\end{equation}
Comparing exponents modulo four gives the multiplier identity
$\chi_{ii'}:=a_{Z_{i'}}/a_{X_i}=(\alpha_{Z_{i'}}/\alpha_{X_i})^\delta$
for the relative permutations of all nine row pairs.
\item Match the constant terms in the second coordinate. Write $S_j(z)=\sum_{k=0}^{j-1}z^k$ and $S_0(z)=0$, so $g^j(v)=\alpha^jv+S_j(\alpha)\beta$. With $\chi=\chi_{ii'}$, equality of the constant terms of the relative permutations in columns 4 and $\delta$ requires
\begin{equation}\label{eq:apm-shift}
 b_{Z_{i'}}-\chi b_{X_i}
 =S_\delta(\alpha_{Z_{i'}})\beta_{Z_{i'}}
 -\chi S_\delta(\alpha_{X_i})\beta_{X_i}.
\end{equation}
For either $r$, the nine equations in the twelve unknowns $b,\beta$ (two per row) have rank eight. Let $d^Z_{i',l}$ denote the constant term in the second coordinate of Z row $i'$, column $l$. In the last column of each half impose
\begin{equation}\label{eq:apm-free}
 (d^Z_{0,3},d^Z_{1,3},d^Z_{2,3},d^Z_{2,7})=\boldsymbol y.
\end{equation}
In each Z row these terms are $S_3(\alpha)\beta$ in column 3 and $\alpha^3b+S_3(\alpha)\beta$ in column 7. The four additional equations raise the rank to 12. Gaussian elimination modulo 5 now gives a unique solution.
\item Starting from the two initial columns, generate the remaining three columns in each half by~\eqref{eq:apm-step}. For a block $[s;c,d]$, the Chinese remainder theorem gives the single-index permutation
\begin{equation}\label{eq:apm-index}
 f_l(x)=195(x+s)+291(cx+d)\pmod{485}.
\end{equation}
Indeed, the residue pairs of $195,291$ are $(1,0),(0,1)$, respectively. For each $0\le x<485$, place a one in row $485i+f^X_{i,l}(x)$ of column $485l+x$ of $H_X$. Construct $H_Z$ analogously using $i',f^Z_{i',l}$. Set all remaining entries to zero.
\end{alglist}
Each multiplier in the first tuple of~\eqref{eq:apm-powers} satisfies $\alpha^4=1$ and $\alpha\ne1$. Thus $S_4(\alpha)=0$ and $g^4=\mathrm{id}$, so both halves return to their initial columns after four steps. Steps 1--3 match the relative permutations of the first column pair for each row pair. Theorem~\ref{thm:branch} extends the match to all 36 pairs and gives orthogonality and both symmetries.

\begin{example}[Initial columns and recurrence for the length-3,880 code]\label{ex:apm-seeds}
Of the six choices retained in Appendix~\ref{app:screen}, take
$\theta=10,\ r=3,\ \boldsymbol y=(0,1,2,0)$.
In the initial shift equations~\eqref{eq:apm-phase}, $\zeta_{Z_1}=22\cdot10=26$ and $\delta_{01}=3$ give $\xi_{Z_1}=22\cdot26=87$. In the second coordinate $\alpha_{Z_2}=3$ and $S_3(3)=3$, so the prescribed constants in~\eqref{eq:apm-free} give $3\beta_{Z_2}=2$ and $2b_{Z_2}+2=0$. Hence $\beta_{Z_2}=b_{Z_2}=4$. For row pair $(0,2)$ we have $\delta=0,\chi=1$, so the matching condition~\eqref{eq:apm-shift} gives $b_{X_0}=4$.

\begin{table}[!htbp]\centering
\caption{Coefficients of the length-3,880 APM--PP code. The first columns are $[\xi;1,0]$ on the left and $[\zeta;a,b]$ on the right. In each half, multiply the shift by 22 modulo 97 and apply $v\mapsto\alpha v+\beta$ modulo 5 to the second output coordinate at each step.}\label{tab:apm-coeff}
\begin{tabular}{@{}crrrrrr@{}}\toprule
Row & $\xi$ & $\zeta$ & $a$ & $b$ & $\alpha$ & $\beta$\\\midrule
$X_0$ & 0 & 0 & 1 & 4 & 2 & 4\\
$X_1$ & 93 & 32 & 4 & 0 & 2 & 0\\
$X_2$ & 50 & 85 & 2 & 0 & 4 & 1\\\midrule
$Z_0$ & 34 & 69 & 2 & 0 & 4 & 0\\
$Z_1$ & 87 & 26 & 4 & 0 & 3 & 2\\
$Z_2$ & 22 & 22 & 1 & 4 & 3 & 4\\\bottomrule
\end{tabular}
\end{table}
In X row 0 of Table~\ref{tab:apm-coeff}, $[0;1,0]$ in column 0 gives $[0;2,4]$ in column 1, and $[0;1,4]$ in column 4 gives $[0;2,2]$ in column 5. To match the verification records, we keep $h_{X_0}(v)=v+4$ and omit the relabeling of the right half described just before~\eqref{eq:initial}.

Both check matrices have size $1455\times3880$, column weight 3, row weight 8, girth 8 and rank 1,453. Thus $k=3880-2\cdot1453=974$ and the rate is 25.10\%. To reconstruct the matrices from Table~\ref{tab:apm-coeff}, only Step~4 of Algorithm~\ref{alg:apm} is needed.\qed
\end{example}

\subsection{Distance verification without restricting the support}\label{sub:apm-distance}
To screen candidates, we looked for logical operators whose entire support was invariant under the scaled cyclic shift $\gamma$. To certify a lower bound, it suffices to move one point of an arbitrary support to its orbit representative. The \href{https://github.com/kasaikenta/sc-lp-distance-data/blob/dcecb53f72549654267c05445a13d5b0c408e178/EVIDENCE.md\#apm-cutoff-38-and-the-tsubame-hit}{search records}~\cite{apmdata} for Example~\ref{ex:apm-seeds} illustrate the distinction.

\begin{example}[Certifying distance 40 from single-qubit orbit representatives]\label{ex:apm-distance}
Number the qubits by $485\lambda+x$ using~\eqref{eq:apm-order}. The within-column translation $\tau_5$ and the scaled cyclic shift $\gamma$ act by
\[
 \tau_5(\lambda,x)=(\lambda,x+5),\qquad
 \gamma(\lambda,x)=(\lambda+2\bmod8,216x\bmod485)
\]
where addition within a column is modulo 485. The residues of 216 modulo 97 and 5 are 22 and 1, respectively. The translation $\tau_5$ cycles through all 97 first coordinates while fixing the second. The shift $\gamma$ groups the $8\cdot5=40$ translation orbits four at a time. This reduces the 3,880 possible seeds to ten per sector. The least indices in the ten orbits are $0,\ldots,4$ and $485,\ldots,489$.

Order the orbits by their least indices. For any nonempty support, take a point in the first orbit it meets and move that point to its representative. The group preserves each orbit setwise, so the image of the support still avoids all earlier orbits~\cite[Supplement, Sec.~5.3]{cheng}~\cite[Sec.~3.1]{qed}. We may therefore exclude all earlier orbits when searching from each representative. The image need not be invariant under $\gamma$.

As in Section~\ref{sub:pruning}, we preserve a path to a minimum support. Suppose at most $R$ more points can be added. If at least $R+1$ checks are unsatisfied, take the first $R+1$ in row order. Each needs an additional point, so at least two must share one. We may thus branch on all points shared by at least two of these checks. Alternatively, we may branch on all neighbors of one unsatisfied check. We discard a branch if a lower bound on the number of additional points exceeds $R$. At zero syndrome we test row-space membership using the original matrix.

At a weight cutoff of 38, the search produced 244,722 seven-point prefixes in the X sector and 243,708 in the Z sector. In each sector we numbered the prefixes from zero and partitioned them by their indices modulo 192,000. Even partition numbers $i$ in the records refer to X and odd numbers to Z. The assigned residue is $7919\lfloor i/2\rfloor\bmod192000$. Since 7,919 and 192,000 are coprime, each residue occurs exactly once per sector. All 384,000 partitions completed without a nontrivial logical operator~\cite{apmdata}. Each check matrix has column weight three, so the sum of the syndrome bits equals the support weight modulo two. This excludes weight 39 as well, giving $d_X,d_Z\ge40$.

At a weight cutoff of 40, the search stopped when partition 30,756 in the X sector yielded a support $U_X$ of weight 40. Table~\ref{tab:apm-support} gives this support and a Z support $U_Z$ of weight 48. We have $H_Z\mathbf1_{U_X}^{\mathsf T}=0$ and $H_X\mathbf1_{U_Z}^{\mathsf T}=0$. Their only common point is $485+326=811$ (index $485\cdot4+326=2266$ in left-then-right order). The indicator vectors thus have inner product one, excluding $\mathbf1_{U_X}$ from the row space of $H_X$ and $\mathbf1_{U_Z}$ from that of $H_Z$. Indeed, appending $\mathbf1_{U_X}$ to $H_X$ raises its rank from 1,453 to 1,454. Hence $d_X=40$ and $40\le d_Z\le48$, so $d=\min(d_X,d_Z)=40$.\qed
\end{example}
The support $U_X$ contains two points in column $\lambda=0$ and none in column $\lambda=2$, to which $\gamma$ sends them. A test confined to invariant supports misses this minimum support.

\subsection{Distance verification for the LP code}\label{sub:lp-results}
We determine the rate and minimum distance of the LP code from Algorithm~\ref{alg:lp}. We establish a lower bound separately for supports meeting the last block column and those disjoint from it, then compare it with the weight of a nontrivial logical operator.

For the matrices in Example~\ref{ex:lp-array}, the period $m=11$ of Example~\ref{ex:lp-count} and the published factors~\cite{appendixdata} give girth 6 and rank 924 in both sectors. Hence $n=2{,}310$, $k=2{,}310-2\cdot924=462$ and the rate is $1/5$.

We split the search as in Section~\ref{sub:split}~\cite[Sec.~3.6]{qed}. For supports meeting the last block column we searched from the 42 representatives per sector in Example~\ref{ex:lp-count} (Table~\ref{tab:seeds}).

For disjoint supports, we examined the two factor kernels separately. Each factor has two block columns. Right multiplication acts transitively within each block column of the factor built from left multiplication, and left multiplication does the same for the other factor. These actions preserve the respective kernels. Thus one single-qubit seed per block column of each factor suffices to test for a nonzero kernel vector within the cutoff.

The rows of $H_X$ sum to the all-ones vector, so all Z logical operators have even weight. We searched through weight 35 in the X sector and 34 in the Z sector. We excluded nontrivial logical operators meeting the last block column and nonzero vectors in the corresponding factor kernels for the disjoint case. Thus $d_X,d_Z\ge36$.

For the upper bound, the published set $S$ of 36 qubits~\cite{appendixdata} has zero X syndrome. Appending its indicator $\mathbf{1}_S$ to $H_Z$ raises the rank to 925. Thus $S$ supports a nontrivial Z logical operator of weight 36 and $d=\min(d_X,d_Z)=d_Z=36$.

\section{Conclusion}\label{sec:en:7}
We used the number of searches that one representative can cover to guide the design of quantum LDPC codes before choosing the entries of the check matrices. The target distance restricts the relevant seed sizes $j$. The lower bound $m/\gcd(m,j)$ then guides the choice of a cyclic symmetry of period $m$.

In PP codes, cycling both halves of the block columns together relates classes of seeds that the translations inherent in CPMs leave distinct. The check weight in this construction is $2m$. For LP codes, adjoining a cyclic direct factor to $K$ guarantees a central cyclic subgroup of order $m$ regardless of the center of $K$. This lets us choose the period subject to a length constraint while keeping the check weights fixed.

All five codes have rates of at least $1/5$ and minimum distances of at least 36. For the length-2,920 APM--PP code with check weight 8, we obtained $36\le d\le40$. Keeping the same column pairs and period, we selected new initial columns and recurrence coefficients for the length-3,880 code. Ten single-qubit seeds per sector sufficed to establish the lower bound. Together with the explicit logical operators, this gives $d_X=40$ and $40\le d_Z\le48$, hence $d=40$. For the $\tricode{2310}{462}{36}$ LP code with checks of weights 9 and 10, a nontrivial Z logical operator of weight 36 matches the lower bound.

The length-3,880 code passed the test for invariant supports, yet the shift takes a weight-40 logical operator to one with a different support. Symmetry reduces the number of seeds, but imposing the same symmetry on a minimum support can lead to an overestimate of the distance. Detecting light noninvariant supports when choosing the coefficients may help us achieve the same distance guarantee at shorter lengths.

\appendices
\section{Extension to APM--PP codes}\label{app:apm}
We retain the CPM shifts of Section~\ref{sec:en:3} in the first coordinate and introduce affine permutations in the second. We derive conditions for keeping the same pairs in both coordinates while preserving the translations and the scaled cyclic shift. We then choose initial permutations and verify orthogonality and column symmetry of the resulting arrays. Appendix~\ref{app:screen} gives the selection procedure for the length-3,880 code.

\subsection{Affine permutation matrices}
The CPM construction extends to affine permutation matrices (APMs)~\cite[Sec.~VII]{pp}~\cite[end of Sec.~III]{lee}. An affine map locates the unique one in each column. Formally, let $P\ge2$, $\mathbb Z_P=\mathbb Z/P\mathbb Z$, and $A,B\in\mathbb Z_P$ with $\gcd(A,P)=1$. Define the affine permutation $f\in\mathfrak S(\mathbb Z_P)$ and its APM $P_f$ by
\[
 f(x)=Ax+B\bmod P,\qquad
 (P_f)_{y,x}=\begin{cases}1& y=f(x),\\0& y\ne f(x).\end{cases}
\]
Bijectivity of $f$ gives one entry equal to 1 in each row as well. For $A=1$, $P_f$ is a CPM with shift $B$. In particular, $P_f=C(B)$ when $P=p$. We identify $f$ with $P_f$ below.

When $P=pq$ for distinct odd primes $p,q$, the Chinese remainder theorem identifies $x$ with $(u,v)=(x\bmod p,x\bmod q)$. We write the two affine maps in four-coefficient notation as
\begin{equation}\label{eq:apm-four}
 [a,b;c,d]\colon (u,v)\longmapsto(au+b,cv+d).
\end{equation}
Let $\mathcal A_{p,q}$ denote the set of all APMs acting by an affine permutation on each coordinate of $\mathbb F_p\times\mathbb F_q$. Thus
\[
 \mathcal A_{p,q}:=
 \bigl\{[a,b;c,d]\mid a\in\mathbb F_p^\times,\ b\in\mathbb F_p,\
 c\in\mathbb F_q^\times,\ d\in\mathbb F_q\bigr\}.
\]
Identifying each matrix with its permutation, we have $\mathcal A_{p,q}\leq\mathfrak S(\mathbb F_p\times\mathbb F_q)$ since these maps are closed under composition and inversion. Reducing $Ax+B$ modulo $p$ and $q$ gives the coefficient correspondence
\begin{equation}\label{eq:apm-crt}
 (A,B)\equiv(a,b)\pmod p,\qquad (A,B)\equiv(c,d)\pmod q.
\end{equation}
Conversely, these congruences determine $A,B$ uniquely modulo $P$. Since $a$ and $c$ are nonzero, $\gcd(A,P)=1$.

\subsection{Pairing condition}
We build both check matrices from APMs. For each X--Z row pair, pairing columns with equal relative permutations ensures orthogonality.

\begin{definition}[APM--PP codes]\label{def:pp}
For each X--Z row pair, an APM--PP code pairs all block columns. From any check in the X row, both columns of a pair lead to the same check in the Z row. Formally, let $H_X$ and $H_Z$ each be a $J\times L$ array of affine permutation matrices of order $P$. Write these arrays as
\[
 H_X=(f^X_{i,l})_{\substack{0\le i<J\\0\le l<L}},
 \qquad
 H_Z=(f^Z_{i',l})_{\substack{0\le i'<J\\0\le l<L}}.
\]
As binary matrices, both have size $JP\times LP$. In block column $l$, let $f^X_{i,l}$ map qubit indices to X-check indices in block row $i$ of $H_X$, and let $f^Z_{i',l}$ map qubit indices to Z-check indices in block row $i'$ of $H_Z$. For $P=pq$, we have $f^X_{i,l},f^Z_{i',l}\in\mathcal A_{p,q}$.
In extending the CPM pairing~\cite[Sec.~III, Definition~1]{lee}, we index the X and Z rows by $i,i'$, respectively. The maps from qubits to checks are the inverses of $e_{il}$ and $d_{i'l}$ in~\cite[Eq.~(14)]{pp}, respectively. The relative permutation from X row $i$ to Z row $i'$ through column $l$ is
\[
 \Phi_{ii'}(l):=f^Z_{i',l}\circ(f^X_{i,l})^{-1}\in\mathfrak S(\mathbb Z_P).
\]
For every X block row $i$ and Z block row $i'$, suppose there exists a partition $\mathcal P_{ii'}$ of the block-column index set $\{0,1,\ldots,L-1\}$ into disjoint pairs such that every $\{l,l'\}\in\mathcal P_{ii'}$ satisfies the following relative permutation equality.
\begin{equation}\label{eq:relative-pair}
 \Phi_{ii'}(l)=\Phi_{ii'}(l').
\end{equation}
We then call the code defined by $H_X,H_Z$ an APM--PP code~\cite[Definition~1 and Theorem~4]{pp} (for CPMs, see~\cite[Sec.~III, Definition~1]{lee}). The partition $\mathcal P_{ii'}$ may depend on the row pair $(i,i')$. \qed
\end{definition}
For $P=pq$, the subgroup property gives $\Phi_{ii'}(l)\in\mathcal A_{p,q}$. The pairing makes the number of qubits shared by an X check and a Z check even. The corresponding rows therefore have zero inner product over the binary field.
The length is $LP$, the row weight is $L$ and the column weight is $J$. If all blocks are CPMs, the pairing condition requires equal shift differences modulo $P$ within each pair. For an odd prime $P=p$, this gives a CPM--PP code as in Definition~\ref{def:cpm}.

Translations within block columns preserve the checks of a CPM--PP code~\cite[Appendix~B.1]{lee}. For general APM--PP codes, even within-column translation symmetry requires separate verification~\cite[Sec.~VII]{pp}. We now design the arrays so that adding the same $e\in\mathbb F_p$ to the first qubit coordinate in every block column preserves each check set. In the four-coefficient notation~\eqref{eq:apm-four}, the translation $u\mapsto u+e$ changes the first check coordinate according to
\[
 a(u+e)+b=(au+b)+ae.
\]
Thus a constant multiplier $a$ across a block row induces a common translation by $ae$ on its checks. Conversely, taking $e=1$ shows that a common check translation across that row requires the same $a$ in every column. Different block rows may use different multipliers.

Within each block row, relabel the check indices by $(r,w)\mapsto(a^{-1}r,w)$. This only reorders the checks, preserving the code. The first coordinate becomes $a^{-1}(au+b)=u+a^{-1}b$. Set $s=a^{-1}b$. For elements of $\mathcal A_{p,q}$ with first multiplier $1$, we use the three-coefficient notation
\begin{equation}\label{eq:apm-triple}
 [s;c,d]:=[1,s;c,d]\colon (u,v)\longmapsto(u+s,cv+d).
\end{equation}
After normalization, every first check coordinate also shifts by $e$. For $\varphi(v)=cv+d$, abbreviate $[s;c,d]$ to $[s;\varphi]$. To obtain the relative permutation, undo the X map $[s_X;\varphi_X]$ and then apply the Z map $[s_Z;\varphi_Z]$. This gives
\begin{equation}\label{eq:apm-relative}
 [s_Z;\varphi_Z]\circ[s_X;\varphi_X]^{-1}
 =[s_Z-s_X;\varphi_Z\circ\varphi_X^{-1}].
\end{equation}
This decomposition of the relative permutation separates the pairing test into equality of shift differences and equality of relative permutations on the second coordinate. For $P=p$, write $q=1$, omit the second coordinate and use only $u\mapsto u+s$.

\subsection{Criterion for column symmetry}
For $P=pq$, take $\mathcal Q=\mathcal B\times\mathbb F_p\times\mathbb F_q$ and extend the permutations of Definitions~\ref{def:pp-ops} and~\ref{def:pp-sym} by leaving $v$ fixed. Thus
\[
 \tau_c(l,u,v)=(l,u+c,v),\quad
 \gamma(l,u,v)=(\rho(l),\mu u,v).
\]
The row support condition~\eqref{eq:row-support} allows check permutations that mix block rows. We now consider permutations preserving each block row. In each X row $i$ and each Z row $i'$, suppress the row index and write $f_l=[s_l;\varphi_l]$ for the block in column $l$. When $q=1$, omit the second coordinate and all conditions on it.

For a within-column translation,
\[
 f_l(u+c,v)=(u+s_l+c,\varphi_l(v)).
\]
Thus every column induces the same check permutation $(r,w)\mapsto(r+c,w)$. The three-coefficient form~\eqref{eq:apm-triple} already ensures within-column translation symmetry.

\begin{theorem}[Scaled cyclic shift symmetry of APM arrays]\label{thm:row-update}
Scaled cyclic shift symmetry preserving each block row requires exactly the shift recurrence of Theorem~\ref{thm:cpm} and one additional condition. At each step, the second coordinate map must be composed on the left with the same affine permutation throughout the row. Formally, for arrays of the form~\eqref{eq:apm-triple}, row permutations preserving each block row and satisfying the column symmetry condition~\eqref{eq:pp-symmetry} exist for $\pi=\gamma$ if and only if for each X and Z block row there are a constant $\eta\in\mathbb F_p$ and an affine permutation $g\in\mathfrak S(\mathbb F_q)$ satisfying the row-wise recurrence
\begin{equation}\label{eq:row-update}
 s_{\rho(l)}=\mu s_l+\eta,\qquad
 \varphi_{\rho(l)}=g\circ\varphi_l
 \qquad(l\in\mathcal B).
\end{equation}
The pair $\eta,g$ may vary from row to row.\qed
\end{theorem}
\noindent\textbf{Proof.}\quad The scaled cyclic shift $\gamma$ sends qubit $(l,u,v)$ to $(\rho(l),\mu u,v)$. If its original check index is $(r,w)=f_l(u,v)$, then $u=r-s_l$ and $v=\varphi_l^{-1}(w)$. Substitution into the destination block gives
\[
 f_{\rho(l)}(\mu u,v)
 =\bigl(\mu r+s_{\rho(l)}-\mu s_l,\,
          (\varphi_{\rho(l)}\circ\varphi_l^{-1})(w)\bigr).
\]
Since each $f_l$ is bijective, each column determines the image of every check in this row. If the same check permutation works for all columns, then $s_{\rho(l)}-\mu s_l$ and $\varphi_{\rho(l)}\circ\varphi_l^{-1}$ are independent of $l$. Denote them by $\eta$ and $g$, respectively. The map $g$ is affine, and we obtain the row-wise recurrence~\eqref{eq:row-update}. Conversely, under this recurrence, every column induces the permutation $(r,w)\mapsto(\mu r+\eta,g(w))$. Combining these permutations across the block rows separately for X and Z gives the row permutation matrices in the column symmetry condition~\eqref{eq:pp-symmetry}.\qed

The row-wise recurrence~\eqref{eq:row-update} describes how the two coordinate maps change as we move from column $l$ to the next column $\rho(l)$. For the first coordinate, multiply the shift $s_l$ by $\mu$ and add $\eta$ to obtain the next shift. For the second coordinate, first apply $\varphi_l$ to $v$ and then apply $g$ to the result. This composition is the permutation $\varphi_{\rho(l)}$ in the next column. Within each block row, both halves use the same $\eta$ and $g$. To obtain the scaled cyclic shift symmetry of Definition~\ref{def:pp-sym}, generate each half from its first column by this recurrence and require that one more step from the last column returns to the first.
\subsection{Preserving the column pairs}
Retain the initial shifts and multiplier of the CPM generation rule~\eqref{eq:cpm-row}.
On the second coordinate, both rows start with the identity on the left. On the right they start with $h_{X_i}$ and $h_{Z_{i'}}$, respectively. At each step to the right, compose on the left with the affine permutations $g_{X_i}$ and $g_{Z_{i'}}$, respectively. The four maps $g_{X_i},g_{Z_{i'}},h_{X_i},h_{Z_{i'}}\in\mathfrak S(\mathbb F_q)$ are affine permutations $v\mapsto cv+d$ over $\mathbb F_q$ with $c\ne0$, and $g_{X_i}^m=g_{Z_{i'}}^m=\mathrm{id}$.
One step to the right in X row $i$ takes $[s;\varphi]$ to $[\mu s;g_{X_i}\circ\varphi]$. In Z row $i'$ use $g_{Z_{i'}}$ instead. Iterating from the first column of each half gives the cyclic generation rule
\begin{equation}\label{eq:row}
\begin{aligned}
 f^{X,\mathrm L}_{i,t}&=f^X_{i,t} &&=[\mu^t s^X_{i,0};g_{X_i}^t],\\
 f^{Z,\mathrm L}_{i',t}&=f^Z_{i',t} &&=[\mu^t s^Z_{i',0};g_{Z_{i'}}^t],\\[2pt]
 f^{X,\mathrm R}_{i,t}&=f^X_{i,m+t} &&=[\mu^t s^X_{i,m};g_{X_i}^t\circ h_{X_i}],\\
 f^{Z,\mathrm R}_{i',t}&=f^Z_{i',m+t} &&=[\mu^t s^Z_{i',m};g_{Z_{i'}}^t\circ h_{Z_{i'}}].
\end{aligned}
\end{equation}
In the cyclic generation rule~\eqref{eq:row}, advancing one column in either half multiplies the shift by $\mu$ and composes the second permutation on the left with $g_{X_i}$ in the X row or $g_{Z_{i'}}$ in the Z row. Since $\mu^m=1$ and $g_{X_i}^m=g_{Z_{i'}}^m=\mathrm{id}$, this also holds at the wraparound in each half. Every column therefore satisfies the row-wise recurrence~\eqref{eq:row-update}. Theorem~\ref{thm:row-update} gives scaled cyclic shift symmetry.

\begin{definition}[APM--PP codes with cyclic structure]\label{def:branch}
We consider APM--PP codes in which each row uses the same recurrence in its left and right halves. Formally, if the arrays specified by the cyclic generation rule~\eqref{eq:row} satisfy the pairing condition of Definition~\ref{def:pp}, we call the resulting code an APM--PP code with cyclic structure.\qed
\end{definition}
In each row, the initial permutations of the two halves and the recurrence determine all remaining permutations. We therefore need no separate search for each column. For $q=1$, the cyclic generation rule~\eqref{eq:row} reduces to the CPM generation rule~\eqref{eq:cpm-row}.

Write the relative permutations in the two halves as follows.
\[
\begin{aligned}
 \Phi^{\mathrm L}_{ii'}(t)&:=\Phi_{ii'}(t)
 = f^{Z,\mathrm L}_{i',t}\circ(f^{X,\mathrm L}_{i,t})^{-1},\\
 \Phi^{\mathrm R}_{ii'}(t)&:=\Phi_{ii'}(m+t)
 = f^{Z,\mathrm R}_{i',t}\circ(f^{X,\mathrm R}_{i,t})^{-1}.
\end{aligned}
\]
For each X row $i$ and Z row $i'$, choose a column-pair offset $0\le\delta_{ii'}<m$. For each $0\le t<m$, pair column $m+t$ in the right half with column $(t+\delta_{ii'})\bmod m$ in the left half. For this pairing, the relative permutation equality~\eqref{eq:relative-pair} takes the form of the following cyclic shift condition.
\begin{equation}\label{eq:offset-pair}
 \Phi^{\mathrm R}_{ii'}(t)=\Phi^{\mathrm L}_{ii'}((t+\delta_{ii'})\bmod m)
 \qquad(0\le t<m).
\end{equation}
The slope condition~\eqref{eq:slope} ensures equality on the first coordinate. For the same offset $\delta_{ii'}$, impose the following second-coordinate matching condition.
\begin{equation}\label{eq:match}
 h_{Z_{i'}} h_{X_i}^{-1}=g_{Z_{i'}}^{\delta_{ii'}}g_{X_i}^{-\delta_{ii'}}.
\end{equation}

\begin{theorem}[Pair partitions and cyclic symmetry]\label{thm:branch}
When the coordinate maps in each row return to their initial values after one turn and each row pair admits a single offset matching the relative permutations in every coordinate, the checks commute and the code has column symmetry. Formally, in the cyclic generation rule~\eqref{eq:row}, suppose that for each X--Z row pair $(i,i')$, $g_{X_i}^m=g_{Z_{i'}}^m=\mathrm{id}$ and the same offset $\delta_{ii'}$ satisfies the slope condition~\eqref{eq:slope} and the second-coordinate matching condition~\eqref{eq:match}. Then the arrays satisfy the pairing condition and $H_XH_Z^{\mathsf T}=0$. The resulting code is an APM--PP code with cyclic structure as in Definition~\ref{def:branch} and has both within-column translation symmetry and scaled cyclic shift symmetry as in Definitions~\ref{def:pp-ops} and~\ref{def:pp-sym}.\qed
\end{theorem}
\noindent\textbf{Proof.}\quad Fix an X row $i$ and a Z row $i'$ and abbreviate $\delta=\delta_{ii'}$. For $0\le t<m$ put $t'=(t+\delta)\bmod m$ and pair the right column $m+t$ with the left column $t'$. Addition of $\delta$ modulo $m$ is a bijection, so each column belongs to exactly one pair.

We first show that the relative permutations agree in each pair. By the cyclic generation rule~\eqref{eq:row} and the relative permutation decomposition~\eqref{eq:apm-relative}, the first-coordinate shifts satisfy the following equalities by the slope condition~\eqref{eq:slope}.
\[
\begin{aligned}
 \mu^t(s^Z_{i',m}-s^X_{i,m})
 &=\mu^{t+\delta}(s^Z_{i',0}-s^X_{i,0})\\
 &=\mu^{t'}(s^Z_{i',0}-s^X_{i,0}).
\end{aligned}
\]
The last equality uses $\mu^m=1$. The initial expression is the shift difference in the right column and the final expression is that in its left partner.

On the second coordinate we compose permutations from right to left. The inverse of the X map in the right column is $(g_{X_i}^t h_{X_i})^{-1}=h_{X_i}^{-1}g_{X_i}^{-t}$. Using the second-coordinate matching condition~\eqref{eq:match} with the same $\delta$ gives
\[
\begin{aligned}
 (g_{Z_{i'}}^t h_{Z_{i'}})(g_{X_i}^t h_{X_i})^{-1}
 &=g_{Z_{i'}}^t(h_{Z_{i'}}h_{X_i}^{-1})g_{X_i}^{-t}\\
 &=g_{Z_{i'}}^t(g_{Z_{i'}}^\delta g_{X_i}^{-\delta})g_{X_i}^{-t}\\
 &=g_{Z_{i'}}^{t+\delta}g_{X_i}^{-(t+\delta)}\\
 &=g_{Z_{i'}}^{t'}(g_{X_i}^{t'})^{-1}.
\end{aligned}
\]
Only adjacent powers of the same permutation were combined. The last equality uses $g_{X_i}^m=g_{Z_{i'}}^m=\mathrm{id}$ and requires no commutativity between distinct permutations. The final expression is the second coordinate of the relative permutation in the left column $t'$. Thus $\Phi^{\mathrm R}_{ii'}(t)=\Phi^{\mathrm L}_{ii'}(t')$, proving the cyclic shift condition~\eqref{eq:offset-pair}. For $q=1$ the second coordinate is absent and the first calculation suffices.

Now fix check indices $y$ in X row $i$ and $y'$ in Z row $i'$. In block column $l$ the unique qubit incident to this X check has within-column index $(f^X_{i,l})^{-1}(y)$. It is incident to the specified Z check exactly when $\Phi_{ii'}(l)(y)=y'$. Since the two relative permutations agree in each pair, the pair contributes either zero or two qubits common to the checks. Their binary inner product is therefore zero. As the row pair and check indices were arbitrary, $H_XH_Z^{\mathsf T}=0$. The pairing condition holds for every row pair, giving an APM--PP code with cyclic structure by Definition~\ref{def:branch}.

Finally we specify the permutations preserving the check sets. In each block row write $f_l(u,v)=(u+s_l,\varphi_l(v))$ and take $g=g_{X_i}$ on the X side or $g=g_{Z_{i'}}$ on the Z side. The translation $\tau_c$ adds $c$ to $u$, so it sends the check index $(r,w)=f_l(u,v)$ to $(r+c,w)$ in every column. For the scaled cyclic shift, the cyclic generation rule~\eqref{eq:row} gives in both halves
\[
 s_{\rho(l)}=\mu s_l,\qquad
 \varphi_{\rho(l)}=g\circ\varphi_l.
\]
At the last column of either half, $\mu^m=1$ restores the initial shift and $g^m=\mathrm{id}$ restores the initial permutation, the identity on the left and the prescribed initial map on the right. Thus the recurrence also holds at wraparound. Consequently,
\[
\begin{aligned}
 f_{\rho(l)}(\mu u,v)
 &=(\mu u+\mu s_l,g(\varphi_l(v)))\\
 &=(\mu r,g(w)).
\end{aligned}
\]
This map is independent of $l$ and bijective since $\mu\ne0$ and $g$ is a permutation. For $q=1$ omit the second coordinate from both maps. Combining the block-row permutations separately on the X and Z sides gives the column symmetry condition~\eqref{eq:pp-symmetry} for both $\tau_c$ and $\gamma$.\qed

The offset specifies a partner in the right half for each column in the left half. When the second coordinate is present, it uses the same pairing. Advancing both columns by one step preserves the pairing. The arrangement that makes the checks commute thus also induces a cyclic action on the translation orbits of seeds. By the conjugation relation for translations~\eqref{eq:conjugation}, two seeds related by a translation remain related by a translation after a cyclic shift. By the periodicity relation~\eqref{eq:periodicity}, every qubit returns to its original position after $m$ shifts.

\subsection{Choosing initial permutations and screening arrays by distance upper bounds}
With the multiplier and update maps fixed, the cyclic generation rule~\eqref{eq:row} determines each half from its first column. We can recover the initial permutations $h_{X_i},h_{Z_{i'}}$ in the right half without searching for each one separately. Let $i_0,i'_0$ denote the first X and Z rows. Relabeling the input $v$ in all columns of the right half by the same permutation allows us to set $h_{X_{i_0}}=\mathrm{id}$. The second-coordinate matching condition~\eqref{eq:match} gives the following reconstruction formulas for the initial permutations.
\begin{equation}\label{eq:initial}
 C_{ii'}=g_{Z_{i'}}^{\delta_{ii'}}g_{X_i}^{-\delta_{ii'}},\qquad
 h_{Z_{i'}}=C_{i_0 i'},\qquad h_{X_i}=C_{i i'_0}^{-1}C_{i_0 i'_0}.
\end{equation}
The first X row fixes every $h_{Z_{i'}}$ and the first Z row then fixes every $h_{X_i}$. It remains to check the second-coordinate matching condition~\eqref{eq:match} on the other row pairs.

A nontrivial logical operator of weight $w$ in the CPM code defined by the first component gives $d\le qw$. For $L>2J$, we obtain $d\le q(J+1)!$ by adapting the cofactor argument in~\cite[Sec.~V-B, Theorem~3]{pp}~\cite[Appendix~A]{lee} without assuming maximal rank for either check matrix. If in addition $q>1$ and $\gcd(m,q-1)=1$, then $d\le(J+1)!$. The \href{https://github.com/kasaikenta/ogawa-kasai-short-cycle-data/blob/70de57a19002c7bbb875a8bf873ef626744f7ceb/checks/distance-bounds.md}{proofs} are given in~\cite{appendixdata}. If any of these bounds falls below the target distance, we can discard the CPM arrays paired with $q$ before choosing the second-coordinate permutations.

In the construction of Theorem~\ref{thm:branch}, let $J=4$ and $L=10$. Assume $s^Z_{i',0}\ne s^X_{i,0}$ for each X--Z row pair. If neither Tanner graph of the first component has a 4-cycle, then $d\le10$, including the case $q=1$ (see the \href{https://github.com/kasaikenta/ogawa-kasai-short-cycle-data/blob/70de57a19002c7bbb875a8bf873ef626744f7ceb/checks/offsets/proof.md}{proof} in~\cite{appendixdata}).

In Step~3 of Algorithm~\ref{alg:build}, also choose an odd prime $q$ distinct from $p$ and set $P=pq$. In Step~4 use the bounds above for the extended code in place of the CPM bounds. In Step~5 choose affine permutations with $g_{X_i}^m=g_{Z_{i'}}^m=\mathrm{id}$, recover the initial permutations using the reconstruction formulas~\eqref{eq:initial}, check the second-coordinate matching condition~\eqref{eq:match} and form the arrays by the cyclic generation rule~\eqref{eq:row}. Test girth, dimension and distance on the resulting arrays. Since the within-column translation $\tau_c$ and the scaled cyclic shift $\gamma$ both fix the second coordinate, the orbit argument of Theorem~\ref{thm:orbits} still applies.

\subsection{An affine extension of a CPM--PP code}
The affine extension keeps the first-coordinate shifts and chooses second-coordinate permutations satisfying the matching condition for the same column pairs. We read the two coordinates of the arrays separately to check orthogonality and column symmetry.

\begin{example}[Construction and column symmetry of the length-2,920 APM--PP code]\label{ex:pp-array}
To verify orthogonality and column symmetry for the code in Example~\ref{ex:affine}~\cite{appendixdata}, set $q=5$ and $P=pq=365$. We list the permutations in row order $X_0,X_1,X_2,Z_0,Z_1,Z_2$.
\[
\bigl(g(v),h(v)\bigr)=
\begin{pmatrix}
3v+4&v\\
3v+1&4v+2\\
4v+4&3v+3\\
4v&3v+3\\
2v&4v+2\\
2v+1&v
\end{pmatrix}.
\]
All 48 blocks of the two arrays belong to $\mathcal A_{73,5}$. Each row has $g^4=\mathrm{id}$. In the three-coefficient notation~\eqref{eq:apm-triple}, $a=1$ and $b=s$. The residue pairs of $220$ and $146$ modulo 73 and 5 are $(1,0)$ and $(0,1)$, respectively. Thus the coefficient correspondence~\eqref{eq:apm-crt} gives
\[
 A\equiv220+146c,\qquad B\equiv220s+146d\pmod{365}.
\]
For example, $[0;3,4]$ in X row 0, column 1 gives $A\equiv220+146\cdot3\equiv293$ and $B\equiv146\cdot4\equiv219\pmod{365}$, hence $x\mapsto293x+219\bmod365$.

Figure~\ref{fig:apm-cycle} extends the shift arrays of Example~\ref{ex:cpm-array} to affine permutations. In a row with affine permutation $g$, the cyclic generation rule~\eqref{eq:row} gives the map $\Psi_g$ represented by the arrows.
\[
 \Psi_g([s;\varphi])=[27s;g\circ\varphi].
\]
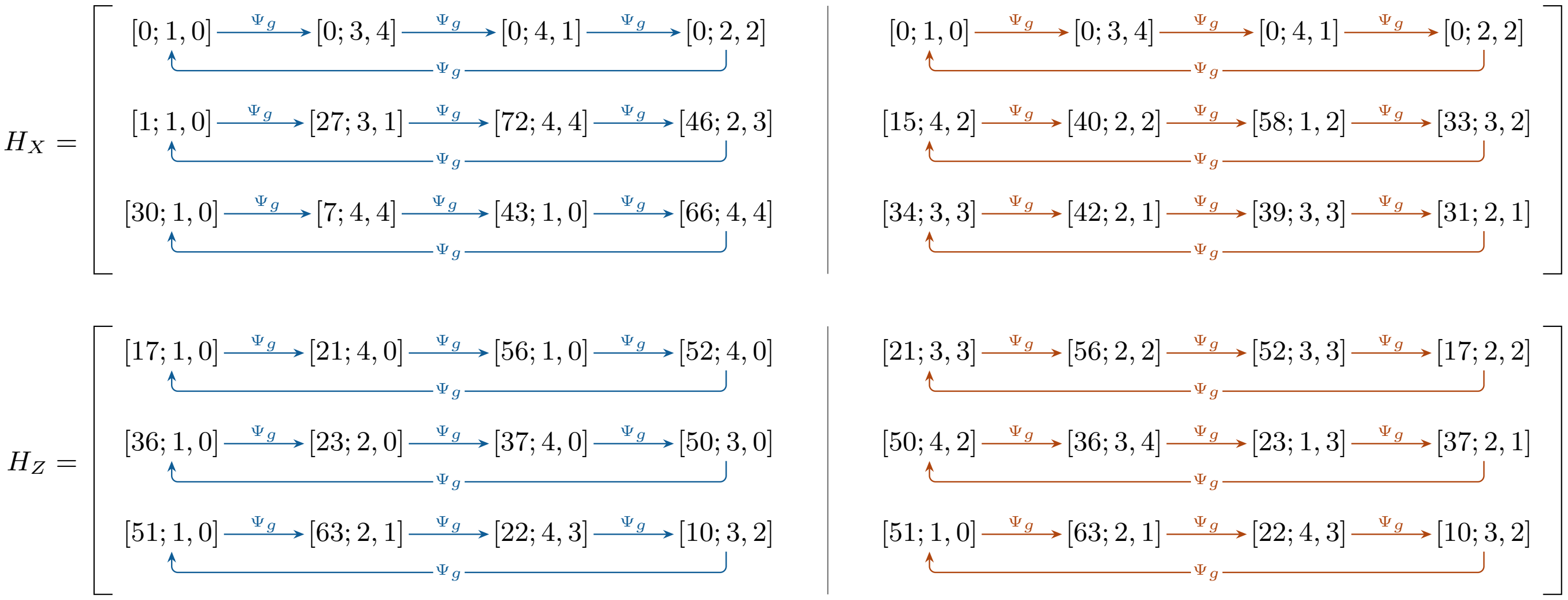
\begin{figure}[!htbp]
\centering
\newcommand{\affcycle}[7]{%
 \begin{scope}[shift={(#1,#2)},color=#3]
  \node[inner sep=1pt,text=black] (u0) at (0,0) {$#4$};
  \node[inner sep=1pt,text=black] (u1) at (1,0) {$#5$};
  \node[inner sep=1pt,text=black] (u2) at (2,0) {$#6$};
  \node[inner sep=1pt,text=black] (u3) at (3,0) {$#7$};
  \foreach \from/\dest in {0/1,1/2,2/3}{
   \draw[affarrow] (u\from.east) -- node[above,inner sep=.4pt,font=\tiny] {$\Psi_g$} (u\dest.west);
  }
  \draw[affarrow,rounded corners=2pt] (u3.south) -- (3,-.4) -- node[fill=white,inner sep=.5pt,font=\tiny] {$\Psi_g$} (0,-.4) -- (u0.south);
 \end{scope}}
\begin{tikzpicture}[x=21.3mm,y=11mm,font=\small,affarrow/.style={line width=.45pt,-{Stealth[length=1.25mm,width=1mm]}}]
\begin{scope}[shift={(0,-0.0)}]
\node[anchor=east] at (-.45,-1.15) {$H_X=$};
\draw (-.32,.28) -- (-.42,.28) -- (-.42,-2.53) -- (-.32,-2.53);
\draw (7.42,.28) -- (7.52,.28) -- (7.52,-2.53) -- (7.42,-2.53);
\draw[black!55] (3.55,.28) -- (3.55,-2.53);
\affcycle{0}{0.0}{firstHalf}{[0;1,0]}{[0;3,4]}{[0;4,1]}{[0;2,2]}
\affcycle{4.1}{0.0}{secondHalf}{[0;1,0]}{[0;3,4]}{[0;4,1]}{[0;2,2]}
\affcycle{0}{-0.95}{firstHalf}{[1;1,0]}{[27;3,1]}{[72;4,4]}{[46;2,3]}
\affcycle{4.1}{-0.95}{secondHalf}{[15;4,2]}{[40;2,2]}{[58;1,2]}{[33;3,2]}
\affcycle{0}{-1.9}{firstHalf}{[30;1,0]}{[7;4,4]}{[43;1,0]}{[66;4,4]}
\affcycle{4.1}{-1.9}{secondHalf}{[34;3,3]}{[42;2,1]}{[39;3,3]}{[31;2,1]}
\end{scope}
\begin{scope}[shift={(0,-3.36)}]
\node[anchor=east] at (-.45,-1.15) {$H_Z=$};
\draw (-.32,.28) -- (-.42,.28) -- (-.42,-2.53) -- (-.32,-2.53);
\draw (7.42,.28) -- (7.52,.28) -- (7.52,-2.53) -- (7.42,-2.53);
\draw[black!55] (3.55,.28) -- (3.55,-2.53);
\affcycle{0}{0.0}{firstHalf}{[17;1,0]}{[21;4,0]}{[56;1,0]}{[52;4,0]}
\affcycle{4.1}{0.0}{secondHalf}{[21;3,3]}{[56;2,2]}{[52;3,3]}{[17;2,2]}
\affcycle{0}{-0.95}{firstHalf}{[36;1,0]}{[23;2,0]}{[37;4,0]}{[50;3,0]}
\affcycle{4.1}{-0.95}{secondHalf}{[50;4,2]}{[36;3,4]}{[23;1,3]}{[37;2,1]}
\affcycle{0}{-1.9}{firstHalf}{[51;1,0]}{[63;2,1]}{[22;4,3]}{[10;3,2]}
\affcycle{4.1}{-1.9}{secondHalf}{[51;1,0]}{[63;2,1]}{[22;4,3]}{[10;3,2]}
\end{scope}
\end{tikzpicture}
\caption{Permutation arrays of the APM--PP code. Each $[s;c,d]$ denotes a shift $s$ modulo 73 and a permutation $v\mapsto cv+d$ modulo 5. In each half, following $\Psi_g$ multiplies $s$ by 27 and composes the permutation on the left with the row permutation $g$. Each cycle has four columns.}\label{fig:apm-cycle}
\end{figure}
Keeping only $s$ in each block recovers the shift arrays $S_X,S_Z$ in Figure~\ref{fig:cpm-cycle}. For example, in X row 1, $g(v)=3v+1$, so $\Psi_g$ takes the initial block $[1;1,0]$ of the left half to $[27;3,1]$. Since $27^4\equiv1\pmod{73}$ and $g^4=\mathrm{id}$, the lower arrow in each half returns from the last block to the first.
In column $365l+x$ of $H_X$, put a $1$ in row $365i+f^X_{i,l}(x)$ for each $i$. Use $i'$ and $f^Z_{i',l}$ in the same way for $H_Z$. Both matrices have size $1095\times2920$, row weight eight and column weight three.

Consider the same row pair $(0,0)$ and column pair $(4,1)$ as in Example~\ref{ex:cpm-array}, with $\delta_{00}=1$. Since $g_{X_0}^{-1}(v)=2v+2$, the second-coordinate matching condition~\eqref{eq:match} becomes
\[
 h_{Z_0}h_{X_0}^{-1}(v)=3v+3
 \equiv4(2v+2)\equiv g_{Z_0}g_{X_0}^{-1}(v)\quad(\bmod\,5).
\]
In the first row of each array, columns $1,4$ give
\[
\begin{aligned}
 f^X_{0,1}(u,v)&=(u,3v+4), & f^Z_{0,1}(u,v)&=(u+21,4v),\\
 f^X_{0,4}(u,v)&=(u,v), & f^Z_{0,4}(u,v)&=(u+21,3v+3).
\end{aligned}
\]
Apply the relative permutation decomposition~\eqref{eq:apm-relative}. In column 1, the X-check index $(r,w)=(u,3v+4)$ gives $u=r$ and $v=2w+2$. Substituting into the Z map gives $4(2w+2)=3w+3$ in $\mathbb F_5$. The X map in column 4 is the identity, so the relative permutation equality~\eqref{eq:relative-pair} reads
\[
 \Phi^{\mathrm L}_{00}(1)(r,w)=\Phi^{\mathrm R}_{00}(0)(r,w)
 =(r+21,3w+3).
\]
For instance, $(r,w)=(1,1)$ maps to $(22,1)$. In the original indices, qubits $(l,x)=(1,74),(4,1)$ both join X check 1 to Z check 241. The entries of the offset matrix satisfy the cyclic shift condition~\eqref{eq:offset-pair} for the other row pairs as well. Shared qubits occur in pairs for every X and Z check, giving $H_XH_Z^{\mathsf T}=0$.

In these indices the three permutations in Definitions~\ref{def:pp-ops} and~\ref{def:pp-sym} are
\[
 \rho=(0\,1\,2\,3)(4\,5\,6\,7),\quad
 \tau_c(l,x)=(l,x+220c),\quad
 \gamma(l,x)=(\rho(l),246x)\quad(x\in\mathbb Z_{365}).
\]
The residues of $246$ modulo 73 and 5 are 27 and 1. The scaled cyclic shift $\gamma$ takes the two qubits above to $(2,319),(5,246)$, both joining X check 27 to Z check 229. The within-column translation $\tau_1$ gives $(1,294),(4,221)$ without changing columns. This illustrates the check permutations in the column symmetry~\eqref{eq:pp-symmetry}. The congruences $246\cdot220\equiv220\cdot27$ and $246^4\equiv1\pmod{365}$ give the conjugation relation for translations~\eqref{eq:conjugation} and the periodicity relation~\eqref{eq:periodicity}.

To search for a nontrivial X logical operator, take the qubits of a length-eight cycle in the Tanner graph of $H_Z$ as a seed. Each arrow is labeled by the Z check (block row, within-row index) joining its two qubits.
\[
 (0,0)\xrightarrow{(2,270)}(4,0)\xrightarrow{(1,342)}(3,219)
 \xrightarrow{(2,229)}(7,219)\xrightarrow{(0,90)}(0,0).
\]
By the definition in Section~\ref{sub:coverage}, the four qubits on this cycle form a seed of type $C_4$. The scaled cyclic shift $\gamma$ maps this seed to $\{(1,0),(5,0),(0,219),(4,219)\}$. One search suffices for the two seeds~\cite[Supplement, Lemma P5]{hz}.\qed
\end{example}

\subsection{Selecting the initial columns and recurrence coefficients}\label{app:screen}
Among the coefficients that preserve the column pairs and the cyclic symmetry, we wish to discard those that give light logical operators as early as possible. We first narrow the choice of shifts in the first coordinate and then vary the permutations in the second. Both stages use supports invariant under the scaled cyclic shift $\gamma$.

The group generated by $\gamma$ partitions the qubits into orbits of size four. A support $S$ with $\gamma S=S$ is a union of such orbits, at most eleven if its weight is at most 44. Assign one variable per orbit. At each check, count the incident points of each orbit modulo two to obtain check equations in 970 variables. Expand each zero-syndrome solution of weight at most eleven to the original qubits. Discard the candidate if the expanded vector lies outside the row space of the check matrix of the same sector. Apply this test in both sectors.

\noindent\paperlabel{alg:screen}{5}Algorithm 5 selects inputs for Algorithm~\ref{alg:apm}. The offsets in~\eqref{eq:apm-delta} remain fixed throughout.
\begin{alglist}
\item Keep $g,h$ from Example~\ref{ex:pp-array} and change the first modulus to 97. Solve~\eqref{eq:apm-phase} for each $\theta\in\mathbb F_{97}$. Require both Tanner graphs to be free of cycles of lengths four and six. Discard any candidate with a nontrivial logical operator of weight at most 44 on an invariant support.
\item Fix one surviving value, $\theta=10$. Each Z check meeting the resulting X logical support $U_0$ in Table~\ref{tab:apm-support} meets it in exactly two points. Each of the 40 points meets three Z checks, giving 60 pairs joined by checks. Record the column of each point and the Z block row joining each pair.
\item Choose new second-coordinate maps. For each $r\in\{2,3\}$, remove duplicates under coordinate relabeling and use the six representatives
\begin{equation}\label{eq:apm-reps}
 \boldsymbol y\in\{(0,0,1,0)\}\ \cup\
 \{(0,1,z,0)\mid z\in\mathbb F_5\}.
\end{equation}
\item Test whether the incidences of $U_0$ persist. Apply $\gamma^j$ to all points simultaneously for $0\le j<4$ and try each of the five second coordinates at one point. Suppose two points in the shifted columns $l,l'$ have second-coordinate outputs $cv+d,c'v'+d'$ in Z row $i'$. To meet the same check they must satisfy
\[
 v'=(cv+d-d')/c'\quad\text{in }\mathbb F_5.
\]
Propagate these values along the connected graph of 60 pairs. Stop a trial when a value conflicts with one already assigned. Retain a candidate only if all 20 trials lead to conflicts.
\item Repeat the invariant-support test of Step~1 on the remaining candidates. Choose one pair of check matrices among the survivors and verify the distance without restricting the support as in Section~\ref{sub:apm-distance}.
\end{alglist}

To obtain the representatives in~\eqref{eq:apm-reps}, normalize the first nonzero entry of $\boldsymbol y$ to one for each $r$ and process the vectors in lexicographic order. Write the second-coordinate map in block row $I$ and column $l$ as $c_{I,l}v+d_{I,l}$. Using the output of X row 0 as the new input in each column gives
\[
 M_{I,l}=c_{I,l}/c_{X_0,l},\qquad V_{I,l}=d_{I,l}-M_{I,l}d_{X_0,l}.
\]
Translate all input coordinates by the same $z\in\mathbb F_5$ and translate each row output to make its constant term in column 0 vanish. Since $M_{I,0}=1$, the new constant term is
$V_{I,l}-V_{I,0}+(1-M_{I,l})z$
in column $l$. List these terms row by row in the interleaved order of~\eqref{eq:apm-order}. Divide the vector by its first nonzero entry, leaving the zero vector unchanged. Retain the original $\boldsymbol y$ only if the lexicographic minimum over the five choices of $z$ is nonzero and has not occurred before. Row and column permutations implement these relabelings. We use the original coordinates for screening.

\begin{example}[Screening the coefficients and choosing the inputs]\label{ex:apm-choice}
In Step~1 of Algorithm~\ref{alg:screen}, 60 of the 97 choices met the cycle conditions. The invariant-support test left twelve values,
$\theta\in\{9,10,25,28,34,40,52,53,58,65,81,89\}$.
At $\theta=10$ we found the support $U_0$. We kept the shifts and chose new second-coordinate maps to avoid the same incidences.

For instance, the points $(\lambda,x)=(0,66),(3,37)$ of $U_0$ share a check in Z row 0. These are columns $l=0,5$ in~\eqref{eq:apm-order}. Their first check coordinates agree since $66+34=37+63$, and their second coordinates agree since $1\equiv2\cdot2+2\pmod5$. With the maps of Table~\ref{tab:apm-coeff}, this pair requires $v=3v'$. Each such equation determines one value from another, which we can compare with the value obtained along a different path.

Of the twelve choices in Step~3, Step~4 removed two and Step~5 removed four more. For $r=2$ the survivors were $\boldsymbol y=(0,1,z,0)$ with $z=0,2,3$. For $r=3$ they were $(0,0,1,0)$ and $(0,1,z,0)$ with $z=2,3$. Example~\ref{ex:apm-seeds} uses one of these six choices. The tests exclude the incidences of $U_0$ and invariant logical supports up to the specified weight. They neither rank the six codes by minimum distance nor establish global optimality of the coefficients.\qed
\end{example}

\begin{table}[H]\centering
\caption{Supports used to select coefficients and bound the distances from above. Each cell lists the values of $x$ in the interleaved numbering $485\lambda+x$. The X support $U_0$ precedes the change of second-coordinate maps. The X and Z supports $U_X,U_Z$ belong to the code in Table~\ref{tab:apm-coeff}~\cite{apmdata}. Columns $\lambda=2,6$ contain no points of $U_X$.}\label{tab:apm-support}
\small\setlength{\tabcolsep}{4pt}\renewcommand{\arraystretch}{1.12}
\begin{tabular}{@{}cclll@{}}\toprule
$l$ & $\lambda$ & $U_0$ (weight 40) & $U_X$ (weight 40) & $U_Z$ (weight 48)\\\midrule
0 & 0 & 66, 80, 91, 337 & 4, 459 & 7, 54, 262, 264, 320, 412\\
4 & 1 & 356, 381, 399, 433 & 147, 149, 179, 262, 265 & 40, 55, 143, 285, 326, 473\\
 & & & 295, 326, 356, 442, 472 & \\
1 & 2 & 30, 256, 259, 354, 373, 398 & & 24, 57, 237, 250, 279, 332\\
5 & 3 & 37, 185, 210, 297, 424, 456 & 10, 58, 88, 183 & 91, 240, 318, 333, 395, 450\\
 & & & 269, 298, 299, 465 & \\\midrule
2 & 4 & 6, 31, 342, 405 & 74, 104 & 124, 165, 187, 267, 334, 417\\
6 & 5 & 201, 226, 343, 474 & 107, 222, 365, 382, 384 & 148, 200, 256, 303, 430, 445\\
 & & & 395, 401, 412, 414, 431 & \\
3 & 6 & 34, 129, 326, 378, 403, 455 & & 109, 137, 235, 347, 364, 442\\
7 & 7 & 126, 157, 275, 300, 382, 449 & 165, 168, 195, 264 & 6, 35, 90, 245, 443, 458\\
 & & & 283, 294, 378, 408 & \\\bottomrule
\end{tabular}
\end{table}

\end{document}